\documentclass[11pt]{article}

\usepackage[margin=1in]{geometry}
\usepackage{graphicx}
\usepackage{amsmath,amssymb}
\usepackage{mathtools}
\usepackage{booktabs}
\usepackage{multirow}
\usepackage{array}
\usepackage{authblk}
\usepackage[numbers,sort&compress]{natbib}
\usepackage[hyphens]{url}
\usepackage[hidelinks]{hyperref}
\usepackage{xcolor}
\usepackage{setspace}

\title{Counter-gradient behavior induced by a surface reaction in Knudsen diffusion
}

\author[1]{Taegeun Kim}
\author[2*]{Sangseung Lee}
\author[1*]{Donghyun You}

\affil[1]{Department of Mechanical Engineering, Pohang University of Science and Technology, 77 Cheongam-ro, Nam-gu, Pohang, Gyeongbuk 37673, Republic of Korea}
\affil[2]{Department of Mechanical Engineering, Inha University, Incheon 22212, Republic of Korea}
\affil[*]{Corresponding authors: \href{mailto:sangseunglee@inha.ac.kr}{sangseunglee@inha.ac.kr}; \href{mailto:dhyou@postech.ac.kr}{dhyou@postech.ac.kr}}

\date{}

\begin{document}

\maketitle

\begin{abstract}
Knudsen diffusion and surface reaction frequently take place together in confined geometries, where both proceed through molecule--wall collisions.
Under these conditions, non-continuum gas transport and reaction-induced changes in species distributions can produce unexpected diffusion behavior.
Here, using a trench as a model confined geometry, we report a previously undescribed behavior of this kind: a surface reaction induces counter-gradient behavior in Knudsen diffusion.
A region forms in which the diffusive mass flux and the gradient of the mass fraction share the same sign, so each species moves from lower to higher mass fraction.
Using a flux-based integral solution from kinetic theory, we identify the source of this behavior.
The solution reproduces the well-known abrupt rise of the surface reaction rate at the closed end under the direct flux from the trench opening.
This flux also shapes the diffusion: the unreacted fraction is reflected at the closed end and accumulates there, producing the counter-gradient behavior.
The extent of the counter-gradient region is determined by the aspect ratio and the reaction probability and exceeds one-fifth of the trench at high aspect ratios.
The physical mechanisms uncovered here provide a basis for understanding how a surface reaction shapes Knudsen diffusion in confined geometries.
\end{abstract}

% \section*{main}
\section*{Introduction}
Diffusion and surface reaction are often closely coupled in confined geometries, making their interplay an important subject of study in many physical systems and technological applications~\cite{grebenkov2020paradigm,benichou2010optimal,malek2001effects,dong2018situ,dong2019deciphering,choolakkal2024competitive}.
In such confined geometries, the characteristic length scale is often small enough that the Knudsen number $\mathrm{Kn}$, the ratio of the mean free path to this length scale, becomes large.
At large $\mathrm{Kn}$, intermolecular collisions become rare and molecule--wall collisions dominate~\cite{kast2000mass,holt2006fast,shu2017fluid}.
Diffusion governed by such collisions is known as Knudsen diffusion, in which molecules travel ballistically between wall collisions~\cite{arya2003knudsen,gruener2008knudsen}.
When a surface reaction takes place, a molecule that strikes a wall may leave it as a different species.
Each wall collision is then both a step of the transport and an opportunity for reaction.

This raises the question of how Knudsen diffusion proceeds when it is coupled with a surface reaction.
Much of the work on this coupling has focused on this question in many fields, including heterogeneous catalysis~\cite{albinsson2020copper,yang2025understanding,lee2023grooved, sun2024gas, kim2024interrogating}, thin-film deposition~\cite{cheimarios2021multiscale,cremers2019conformality,chen2023multiscale,cale2007two,al2004arbitrary}, porous media~\cite{drake1988gas,tomadakis2007diffusion} and surfaces with microscale roughness~\cite{zhang2023theoretical}.
These studies have analyzed the coupling with approaches ranging from diffusion--reaction models with a Knudsen or an effective diffusivity to ballistic transport, Monte Carlo and analytic models.
Diffusion with a surface reaction in a confined geometry is in this sense a mature subject, studied across these fields for decades.
Together, these studies highlight the broad importance of this coupling, whose consequences for the diffusion can extend beyond familiar expectations.

In this study, we identify a previously unreported diffusion behavior that is driven by a surface reaction: counter-gradient behavior in Knudsen diffusion.
Previous studies have reported transport behavior beyond familiar expectations in confined geometries, but in systems where no surface reaction takes place~\cite{keerthi2018ballistic,sabouri2023inversion}.
We take a trench as a model confined geometry, one widely used to study diffusion with a surface reaction~\cite{ding2021multiphysics,lee2023grooved,garcia2025spatially,hammond2014cysteine,sun2014arbitrary,bohme2023direct,kang2013electrochemical,cremers2019conformality,kumar2008growth,zhang2023theoretical}.
Deep inside it, the diffusive mass flux points toward increasing mass fraction, so that the flux and the gradient of the mass fraction have the same sign.
This behavior is distinct from the uphill diffusion of multicomponent mixtures, since the mixture here is binary and its two species, the reactant and the product, are assigned identical molecular properties~\cite{krishna2015uphill}.
We trace its origin with a flux-based integral solution from kinetic theory that resolves where the molecules at each point have come from, and find that it appears for both the reactant and the product but arises from a different source for each.
For the reactant, the source is the unreacted reactant reflected at the closed end; for the product, it is the product generated at the side walls.
At the closed end, a direct flux of the reactant from the trench opening abruptly increases the surface reaction.
Although this increase in the surface reaction is well established~\cite{talukdar2018superconformal, cale1990free, cremers2019conformality}, how the same flux acts on the diffusion has remained unknown.
This flux also gives rise to the counter-gradient behavior: its unreacted part is reflected at the closed end and raises the mass fraction again.
The region of counter-gradient behavior occupies a substantial part of the trench, covering more than one-fifth of it at high aspect ratios.
Recent studies have highlighted the importance of accurately describing diffusion in confined geometries~\cite{choolakkal2024competitive,choolakkal2025using}, and our findings show that such descriptions need to account for the counter-gradient behavior that a surface reaction can induce.

\section*{Results}
\subsection*{Problem statement}
\begin{figure}[t!]
    \centering
    \includegraphics[width=0.8\linewidth]{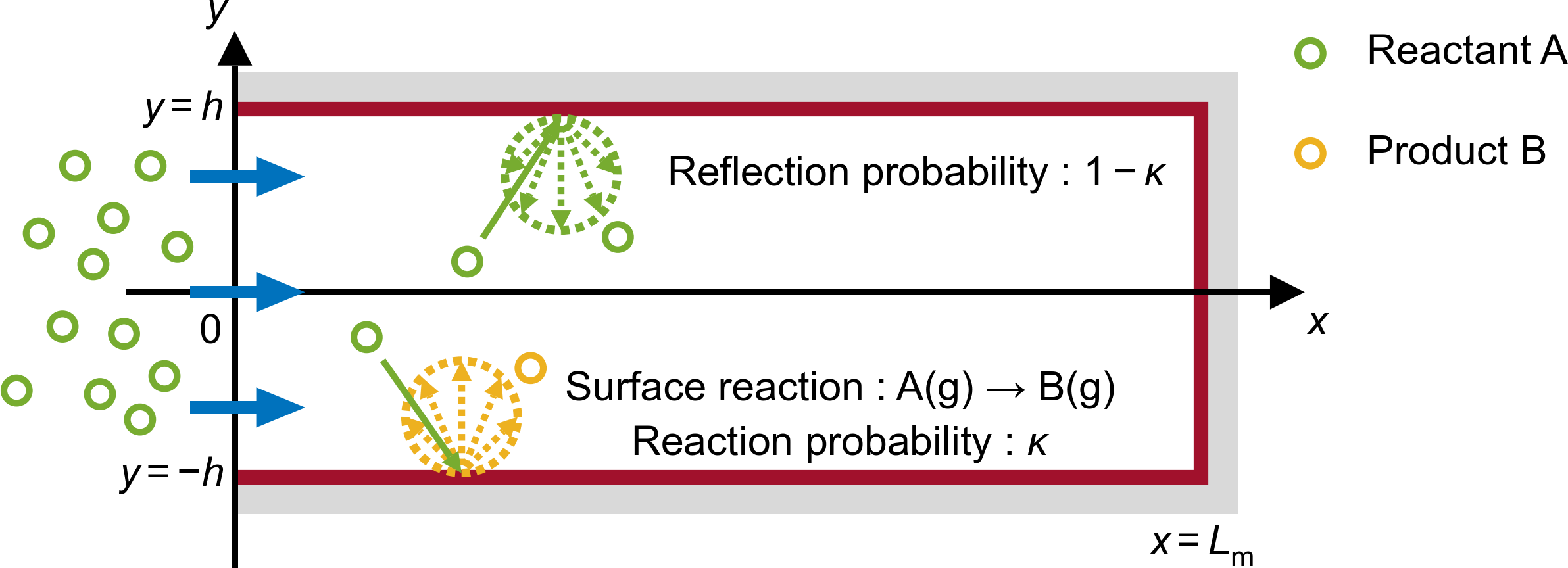}
    \caption{\textbf{Configuration of the two-dimensional trench.}
    The trench has height $2h$ and length $L_{\mathrm{m}}$, with the trench opening at $x=0$ and the depth direction along $x$.
    The reactant $\mathrm{A}$ (green) enters through the opening with a Maxwellian velocity distribution (blue arrows).
    The upper and lower side walls ($y=\pm h$) and the closed end ($x=L_{\mathrm{m}}$) are reacting walls (red), on which the incoming reactant is converted to the product $\mathrm{B}$ (yellow) through the surface reaction $\mathrm{A(g)}\!\rightarrow\!\mathrm{B(g)}$ with reaction probability $\kappa$; all of the product is emitted diffusely, and molecules that strike a wall without reacting undergo fully diffuse reflection, with probability $1-\kappa$.
    Here, the incoming reactant is represented by the green solid arrow and the outgoing molecule by the dashed arrows, green for the reflected reactant and yellow for the product.
    The length of each dashed arrow is proportional to the probability of leaving along that direction, so their tips trace the dashed circle.
    }
    \label{fig:config}
\end{figure}

We consider a two-dimensional trench of height $2h$ and length $L_{\mathrm{m}}$, with the opening at $x=0$, the upper and lower side walls at $y=\pm h$ and the closed end at $x=L_{\mathrm{m}}$ (Fig.~\ref{fig:config}).
The aspect ratio is $L_{\mathrm{m}}/(2h)$, and $\mathrm{Kn}$ is based on $2h$.
The reactant $\mathrm{A}$ enters through the opening from a reservoir at equilibrium.
The product $\mathrm{B}$ is generated on the walls by the surface reaction $\mathrm{A(g)}\!\rightarrow\!\mathrm{B(g)}$ with reaction probability $\kappa$, and both the product and the unreacted reactant leave the walls diffusely.
The reactant and the product are assigned identical molecular properties, which excludes any diffusion driven by molecular differences~\cite{krishna2015uphill}.
The system is steady, isothermal and isobaric, so diffusion and surface reaction are the only governing mechanisms.

\subsection*{Flux-based integral solution and its validation}
% Construction and validation of the flux-based integral solution
We construct a flux-based integral solution from kinetic theory that gives the species distribution and the flux inside the trench as well as the surface reaction rate on its walls.
The solution is obtained in the free-molecular limit, in which intermolecular collisions are absent.
Consequently, molecules travel ballistically between the boundaries and preserve their properties along their trajectories.
The field at any interior point is then the superposition of the contributions carried by molecules leaving the four boundaries---the trench opening, the upper and lower side walls and the closed end~\cite{cai2020highly}.
For each species $i$, the integral solution gives the contribution of each boundary $b$ to the number density and to the molecular fluxes along $x$ and $y$, written $n_{i}^{b}$, $\Gamma_{x,i}^{b}$ and $\Gamma_{y,i}^{b}$.
Here, $i \in \{\mathrm{A},\,\mathrm{B}\}$ and $b \in \{\mathrm{open},\,\mathrm{upper},\,\mathrm{lower},\,\mathrm{end}\}$.
Summing these contributions gives the resulting fields $n_{i}$, $\Gamma_{x,i}$ and $\Gamma_{y,i}$:
\begin{align}
n_{i} &= \sum_{b} n_{i}^{b}, \label{eq:contrib_n}\\
\Gamma_{x,i} &= \sum_{b} \Gamma_{x,i}^{b}, \label{eq:contrib_gx}\\
\Gamma_{y,i} &= \sum_{b} \Gamma_{y,i}^{b}. \label{eq:contrib_gy}
\end{align}
The mass fraction $Y_i$ and the components of the diffusive mass flux $j_{x,i}$ and $j_{y,i}$ then follow from these fields,
\begin{align}
Y_i &= \frac{m_i\, n_i}{\sum_j m_j\, n_j}, \label{eq:Y}\\
j_{x,i} &= m_i\, \Gamma_{x,i} - Y_i \sum_j m_j\, \Gamma_{x,j}, \label{eq:jx}\\
j_{y,i} &= m_i\, \Gamma_{y,i} - Y_i \sum_j m_j\, \Gamma_{y,j}, \label{eq:jy}
\end{align}
where $m_i$ is the molecular mass and the sum over $j$ is taken over all species.
The derivation of the integral solution and the numerical procedure are given in Methods.

\begin{figure}[t!]
    \centering
    \includegraphics[width=\linewidth]{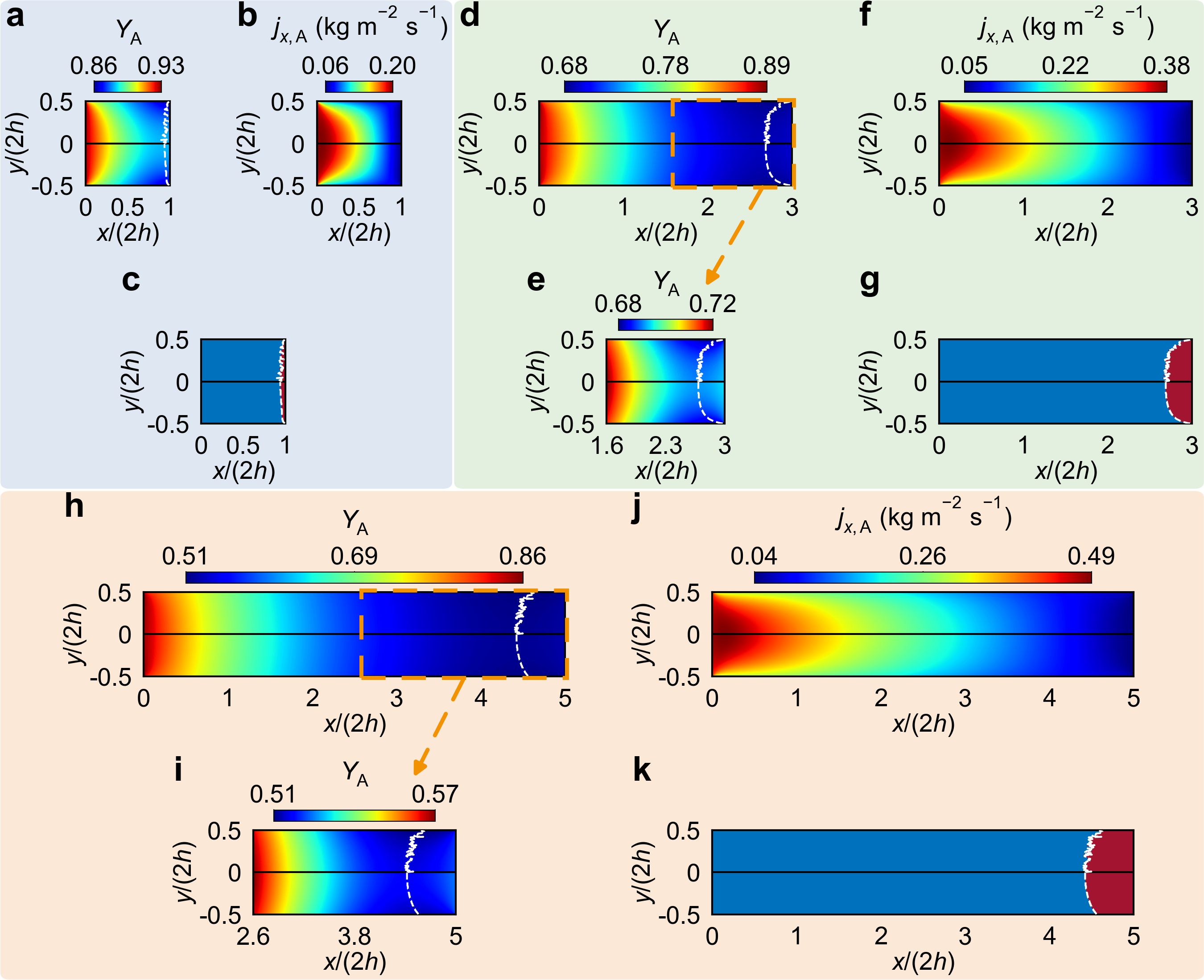}
    \caption{\textbf{Validation of the flux-based integral solution against direct simulation Monte Carlo (DSMC) results.}
    \textbf{a--c}, \textbf{d--g} and \textbf{h--k} correspond to aspect ratios of $1$, $3$ and $5$, respectively, at a Knudsen number $\mathrm{Kn}=100$ and a reaction probability $\kappa=0.05$.
    The coordinates $x$ and $y$ are normalized by the trench height $2h$.
    In each contour the upper half ($y>0$) is the DSMC result and the lower half ($y<0$) is the integral solution, separated by the black solid line at $y=0$.
    \textbf{a}, \textbf{d}, \textbf{h} Reactant mass fraction $Y_{\mathrm{A}}$.
    \textbf{e}, \textbf{i} Zoomed-in view of $Y_{\mathrm{A}}$.
    \textbf{b}, \textbf{f}, \textbf{j} Diffusive mass flux of the reactant along $x$, $j_{x,\mathrm{A}}$.
    \textbf{c}, \textbf{g}, \textbf{k} The counter-gradient region is shown in red where the product of $j_{x,\mathrm{A}}$ and the gradient of $Y_{\mathrm{A}}$ along $x$ is positive, and the remaining region in blue.
    In DSMC, the counter-gradient region is taken as that beyond the $Y_{\mathrm{A}}$ minimum.
    The white dashed line marks where $Y_{\mathrm{A}}$ attains its minimum along $x$.
    The orange boxes in \textbf{d} and \textbf{h} mark the regions shown in \textbf{e} and \textbf{i}.
    }
    \label{fig:validation_contour}
\end{figure}

\begin{figure}[t!]
    \centering
    \includegraphics[width=0.99\linewidth]{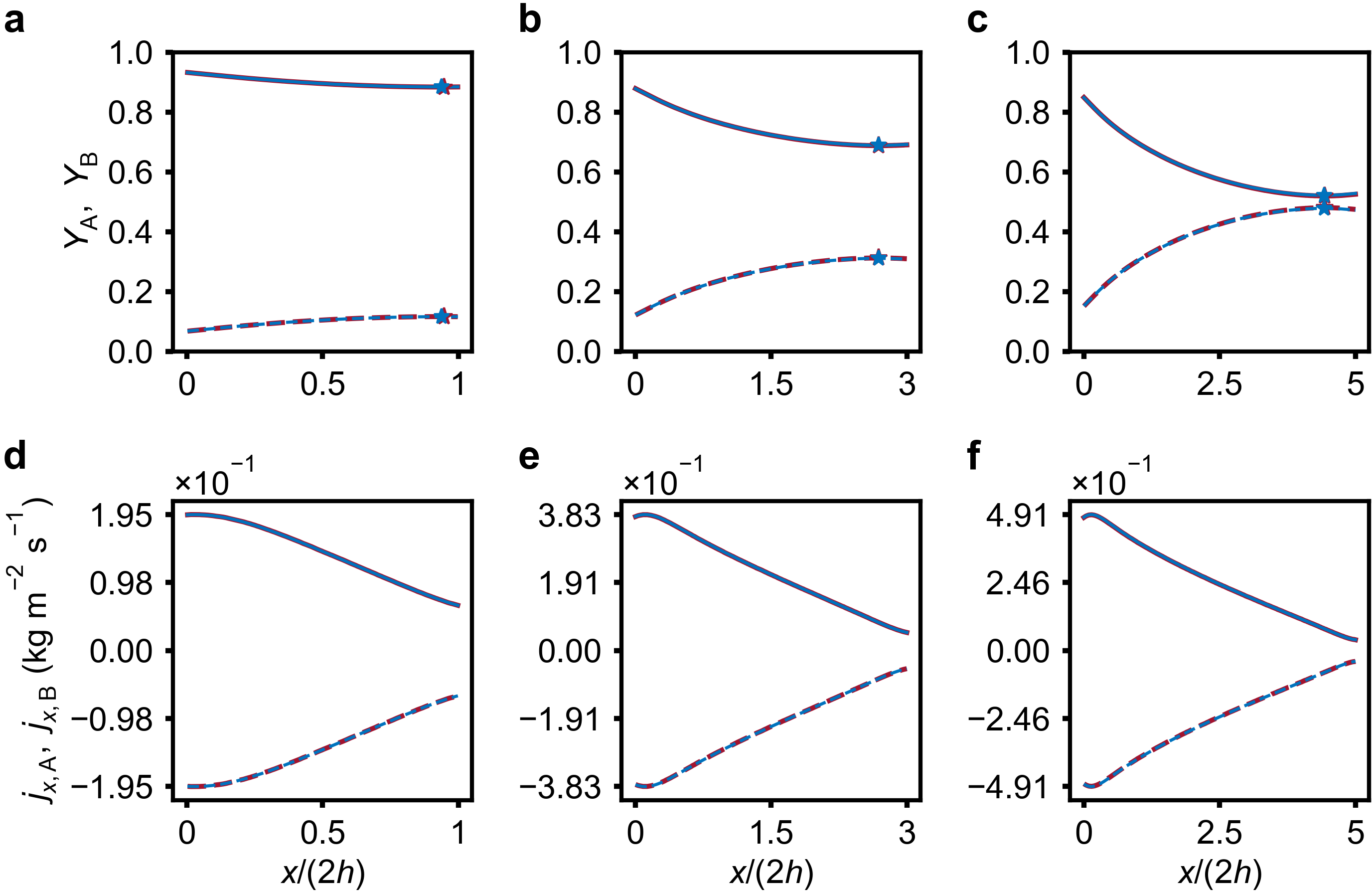}
    \caption{\textbf{Validation of the flux-based integral solution against the DSMC results along the centerline.}
    The integral solution is compared with the DSMC results along the centerline ($y=0$) at a Knudsen number $\mathrm{Kn}=100$ and a reaction probability $\kappa=0.05$.
    The coordinate $x$ is normalized by the trench height $2h$.
    \textbf{a--c} Mass fractions of the reactant and the product, $Y_{\mathrm{A}}$ and $Y_{\mathrm{B}}$, at aspect ratios of $1$, $3$ and $5$, respectively.
    \textbf{d--f} Diffusive mass fluxes of the reactant and the product along $x$, $j_{x,\mathrm{A}}$ and $j_{x,\mathrm{B}}$, at the same aspect ratios.
    Red, DSMC; blue, integral solution.
    Solid lines, the reactant; dashed lines, the product.
    Stars, the minimum of $Y_{\mathrm{A}}$ and the maximum of $Y_{\mathrm{B}}$.
    }
    \label{fig:validation_centerline}
\end{figure}

The integral solution is validated against direct simulation Monte Carlo (DSMC) results.
The DSMC setup is described in Methods.
Both $Y_{\mathrm{A}}$ and $j_{x,\mathrm{A}}$ are compared for aspect ratios of $1$, $3$ and $5$ at $\mathrm{Kn}=100$ and $\kappa=0.05$ (Fig.~\ref{fig:validation_contour}).
For all three cases, $Y_{\mathrm{A}}$ decreases from the opening but increases again beyond its minimum (Fig.~\ref{fig:validation_contour}a, d, e, h, i).
By contrast, $j_{x,\mathrm{A}}$ is directed toward the closed end everywhere and never reverses direction (Fig.~\ref{fig:validation_contour}b, f, j).
Therefore, the counter-gradient region, where the product of $j_{x,\mathrm{A}}$ and the gradient of $Y_{\mathrm{A}}$ along $x$ is positive, lies in the deep part of the trench beyond this minimum (Fig.~\ref{fig:validation_contour}c, g, k).
In DSMC, the region is defined beyond the minimum of $Y_{\mathrm{A}}$ rather than from its gradient because differentiation amplifies statistical noise~\cite{hadjiconstantinou2003statistical,tatsios2025dsmc}.
A more direct comparison is provided by the centerline ($y=0$) profiles (Fig.~\ref{fig:validation_centerline}).
The minimum of $Y_{\mathrm{A}}$ and the maximum of $Y_{\mathrm{B}}$ lie near the closed end (Fig.~\ref{fig:validation_centerline}a--c).
For aspect ratios of $1$, $3$ and $5$, the minimum of $Y_{\mathrm{A}}$ lies at $x/(2h)=0.938$, $2.688$ and $4.423$ in the integral solution and at $0.947$, $2.684$ and $4.428$ in the DSMC results.
Relative to the DSMC results, the positions in the integral solution differ by less than 1\%.
Along the whole centerline, $j_{x,\mathrm{A}}$ is positive and $j_{x,\mathrm{B}}$ is negative (Fig.~\ref{fig:validation_centerline}d--f), so the reactant is carried toward the closed end and the product toward the opening.
With only two species, $Y_{\mathrm{B}}=1-Y_{\mathrm{A}}$ and $j_{x,\mathrm{B}}=-j_{x,\mathrm{A}}$ (equations~(\ref{eq:Y}) and~(\ref{eq:jx})), so the two profiles mirror each other.
The integral solution and the DSMC results match closely for both species at every aspect ratio.

\subsection*{Origin of the counter-gradient behavior}
\begin{figure}[t!]
    \centering
    \includegraphics[width=\linewidth]{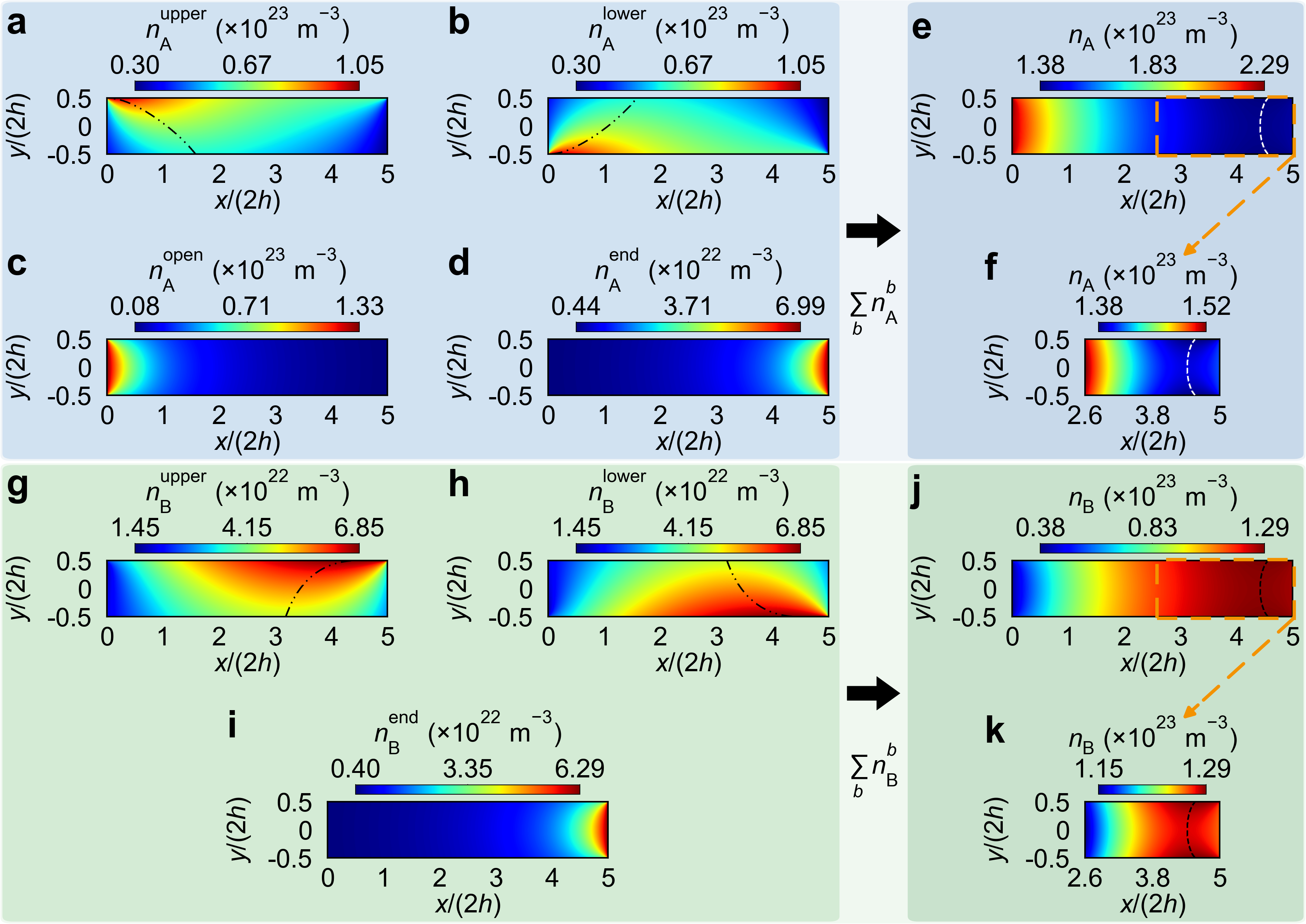}
    \caption{\textbf{Contributions of the individual boundaries to the number densities of the reactant and the product.}
    Results from the integral solution for an aspect ratio of $5$ and a reaction probability $\kappa=0.05$.
    The coordinates $x$ and $y$ are normalized by the trench height $2h$.
    Each contribution is written as $n_{i}^{b}$: the superscript $b$ is the trench opening, the upper or lower side wall or the closed end; the subscript $i$ is the reactant $\mathrm{A}$ or the product $\mathrm{B}$.
    \textbf{a--d} $n_{\mathrm{A}}^{\mathrm{upper}}$, $n_{\mathrm{A}}^{\mathrm{lower}}$, $n_{\mathrm{A}}^{\mathrm{open}}$ and $n_{\mathrm{A}}^{\mathrm{end}}$.
    \textbf{e} Resulting field $n_{\mathrm{A}}$ obtained by adding \textbf{a}--\textbf{d} as in equation~(\ref{eq:contrib_n}) (black arrow). \textbf{f} Zoomed-in view of the orange box in \textbf{e}.
    \textbf{g--i} $n_{\mathrm{B}}^{\mathrm{upper}}$, $n_{\mathrm{B}}^{\mathrm{lower}}$ and $n_{\mathrm{B}}^{\mathrm{end}}$.
    \textbf{j} Resulting field $n_{\mathrm{B}}$ obtained by adding \textbf{g}--\textbf{i} as in equation~(\ref{eq:contrib_n}) (black arrow). \textbf{k} Zoomed-in view of the orange box in \textbf{j}.
    Dot-dot-dashed lines, maxima of the side wall contributions; white and black dashed lines, minimum of $n_{\mathrm{A}}$ and maximum of $n_{\mathrm{B}}$.}
    \label{fig:results_numberdensity}
\end{figure}

The number density is decomposed into the contributions of the individual boundaries (equation~(\ref{eq:contrib_n})), which reveal the origin of the counter-gradient behavior.
These contributions and the resulting field are shown in Fig.~\ref{fig:results_numberdensity} for an aspect ratio of $5$ and $\kappa=0.05$.
For the reactant, the contributions from the upper and lower side walls attain their maxima close to the opening (Fig.~\ref{fig:results_numberdensity}a, b), not at a boundary or the mid-depth ($x=L_{\mathrm{m}}/2$).
The locations of these maxima arise from the side wall number densities of the reactant, $n_{0,\mathrm{A}}^{\mathrm{upper}}$ and $n_{0,\mathrm{A}}^{\mathrm{lower}}$ in equations~(\ref{eq:upper_n_dec}) and~(\ref{eq:lower_n_dec}).
These contributions have their maxima at the mid-depth for $\kappa=0$ (Supplementary Figs.~1a, b and~2a) since $n_{0,\mathrm{A}}^{\mathrm{upper}}$ and $n_{0,\mathrm{A}}^{\mathrm{lower}}$ are then constant along the walls (Supplementary Fig.~3a).
For $\kappa>0$, they are no longer constant but concentrated near the opening (Supplementary Fig.~3a), because reaction removes the reactant on its way to the closed end.
The maxima of the contributions therefore shift from the mid-depth closer to the opening as $\kappa$ increases (Supplementary Figs.~1c--f and~2b, c).
At the same time the side wall contributions weaken, vanishing at $\kappa=1$ because no reactant then leaves the walls.
The contribution from the opening decreases monotonically toward the closed end (Fig.~\ref{fig:results_numberdensity}c) since the opening subtends a smaller angle deeper in the trench (equation~(\ref{eq:open_n})).
By contrast, the contribution from the closed end increases in the same direction (Fig.~\ref{fig:results_numberdensity}d).
This contribution arises because the fraction $1-\kappa$ of the reactant reaching the closed end is reflected and accumulates there.
This reflected reactant leaves as an outgoing normal flux (Supplementary Fig.~4a, b).
The flux increases abruptly at the corners where the side walls meet the closed end, mainly through a step increase in the contribution from the opening (orange curve in Supplementary Fig.~4a).
This step increase occurs because the closed end faces the opening directly whereas the side walls see it obliquely.
Consequently, even more reactant accumulates at the closed end.
The resulting field of the reactant number density decreases and then increases again near the closed end beyond its minimum (Fig.~\ref{fig:results_numberdensity}e, f) under the influence of this closed-end contribution.
Since the two species share the same mass and the number density of the mixture is uniform, $Y_{\mathrm{A}}$ is proportional to $n_{\mathrm{A}}$ (equation~(\ref{eq:Y})), so $Y_{\mathrm{A}}$ increases again near the closed end.
As a result, this closed-end contribution produces counter-gradient behavior of the reactant over 10.8\% of the trench area.

For the product, the contributions from the upper and lower side walls attain their maxima close to the closed end (Fig.~\ref{fig:results_numberdensity}g, h).
Similar to the reactant, these maxima arise from the side wall number densities of the product, $n_{0,\mathrm{B}}^{\mathrm{upper}}$ and $n_{0,\mathrm{B}}^{\mathrm{lower}}$ in equations~(\ref{eq:upper_n_dec}) and~(\ref{eq:lower_n_dec}).
However, these densities are constant at $\kappa=1$ rather than $\kappa=0$ (Supplementary Fig.~3b), so the contributions have their maxima at the mid-depth for $\kappa=1$ (Supplementary Figs.~1k, l and~2f).
For $\kappa<1$, they are no longer constant but concentrated near the closed end (Supplementary Fig.~3b), because reaction depletes the reactant on the way in and leaves the product in its place.
The maxima of the contributions therefore shift from the mid-depth closer to the closed end as $\kappa$ decreases (Supplementary Figs.~1g--j and~2d, e).
At the same time the side wall contributions weaken, vanishing at $\kappa=0$ because no product then forms.
The opening makes no contribution because no product enters through it.
The contribution from the closed end increases monotonically deeper into the trench, as for the reactant (Fig.~\ref{fig:results_numberdensity}i).
The resulting field of the product number density increases and then decreases again near the closed end beyond its maximum (Fig.~\ref{fig:results_numberdensity}j, k).
This maximum cannot arise from the closed-end contribution alone but forms under the influence of the side wall contributions.
As with the reactant, $Y_{\mathrm{B}}$ follows $n_{\mathrm{B}}$ and peaks near the closed end.
Hence, the counter-gradient behavior of the product arises primarily from these side wall contributions and extends over the same region as for the reactant.

\begin{figure}[t!]
    \centering
    \includegraphics[width=\linewidth]{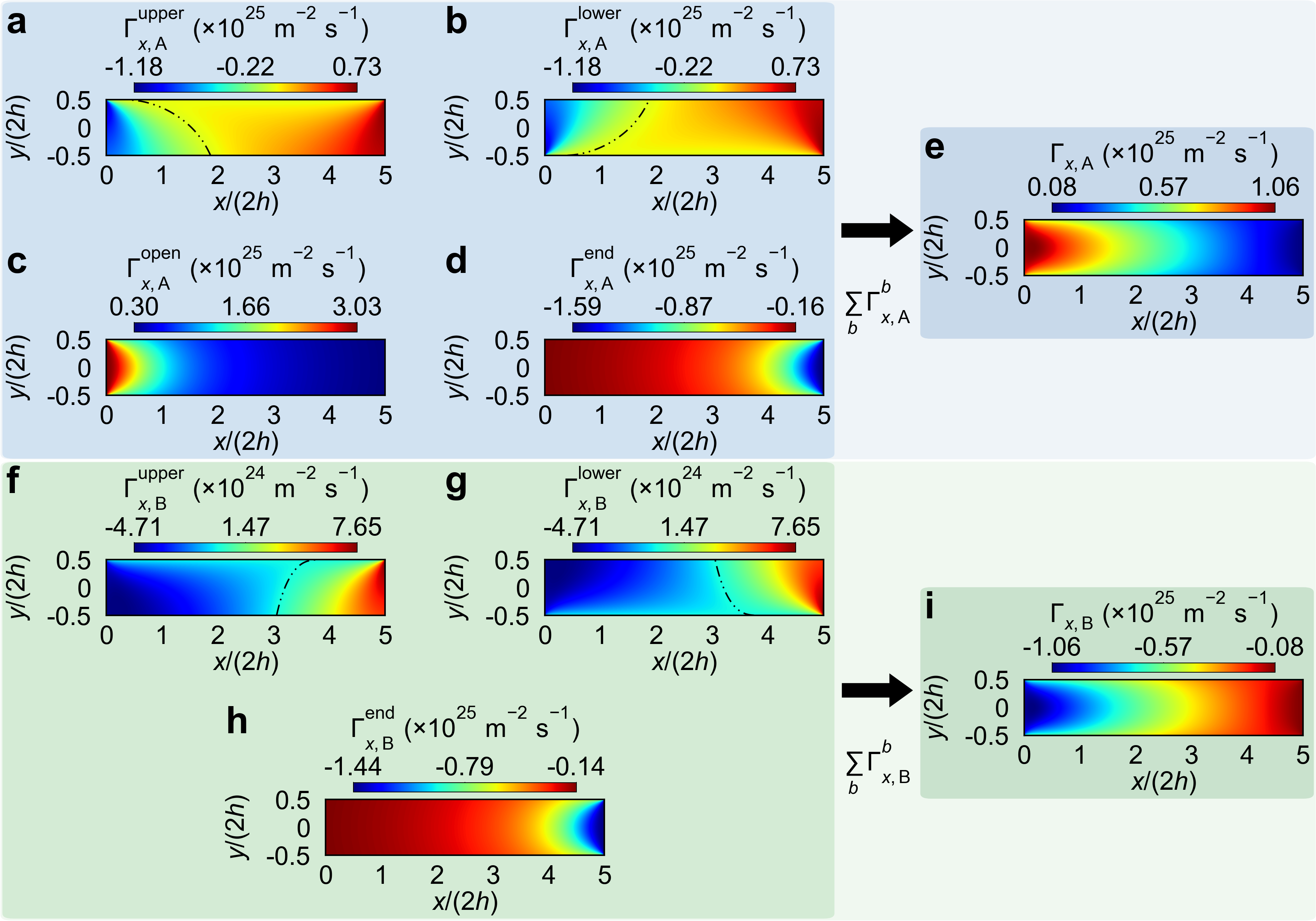}
    \caption{\textbf{Contributions of the individual boundaries to the molecular fluxes along $x$ of the reactant and the product.}
    Same case as in Fig.~\ref{fig:results_numberdensity}.
    The coordinates $x$ and $y$ are normalized by the trench height $2h$.
    Each contribution is written as $\Gamma_{x,i}^{b}$: the superscript $b$ is the trench opening, the upper or lower side wall or the closed end; the subscript $i$ is the reactant $\mathrm{A}$ or the product $\mathrm{B}$.
    \textbf{a--d} $\Gamma_{x,\mathrm{A}}^{\mathrm{upper}}$, $\Gamma_{x,\mathrm{A}}^{\mathrm{lower}}$, $\Gamma_{x,\mathrm{A}}^{\mathrm{open}}$ and $\Gamma_{x,\mathrm{A}}^{\mathrm{end}}$.
    \textbf{e} Resulting field $\Gamma_{x,\mathrm{A}}$ obtained by adding \textbf{a}--\textbf{d} as in equation~(\ref{eq:contrib_gx}) (black arrow).
    \textbf{f--h} $\Gamma_{x,\mathrm{B}}^{\mathrm{upper}}$, $\Gamma_{x,\mathrm{B}}^{\mathrm{lower}}$ and $\Gamma_{x,\mathrm{B}}^{\mathrm{end}}$.
    \textbf{i} Resulting field $\Gamma_{x,\mathrm{B}}$ obtained by adding \textbf{f}--\textbf{h} as in equation~(\ref{eq:contrib_gx}) (black arrow).
    Dot-dot-dashed lines, where the side wall contributions reverse direction along $x$.}
    \label{fig:results_flux}
\end{figure}

The molecular flux is decomposed into the contributions of the individual boundaries (equations~(\ref{eq:contrib_gx}) and~(\ref{eq:contrib_gy})).
These contributions and the resulting field along $x$ are shown in Fig.~\ref{fig:results_flux} for the same case.
For the reactant, the contributions from the upper and lower side walls reverse direction close to the opening (Fig.~\ref{fig:results_flux}a, b).
These reversal locations are also governed by $n_{0,\mathrm{A}}^{\mathrm{upper}}$ and $n_{0,\mathrm{A}}^{\mathrm{lower}}$ in equations~(\ref{eq:upper_gx_dec}) and~(\ref{eq:lower_gx_dec}).
These locations lie at the mid-depth for $\kappa=0$, move closer to the opening as $\kappa$ increases (Supplementary Figs.~5a--f and~6a--c) and disappear at $\kappa=1$.
The contribution from the opening decreases toward the closed end because the opening is seen at a narrower angle from deeper in the trench (Fig.~\ref{fig:results_flux}c and equation~(\ref{eq:open_gx})).
By contrast, the contribution from the closed end is directed toward the opening and its magnitude grows toward the closed end (Fig.~\ref{fig:results_flux}d).
The resulting field of the reactant flux is directed toward the closed end and decreases in magnitude along the way (Fig.~\ref{fig:results_flux}e).

For the product, the contributions from the upper and lower side walls reverse direction close to the closed end (Fig.~\ref{fig:results_flux}f, g).
As with the reactant, these reversal locations are governed by $n_{0,\mathrm{B}}^{\mathrm{upper}}$ and $n_{0,\mathrm{B}}^{\mathrm{lower}}$ in equations~(\ref{eq:upper_gx_dec}) and~(\ref{eq:lower_gx_dec}).
These locations lie at the mid-depth for $\kappa=1$, move closer to the closed end as $\kappa$ decreases (Supplementary Figs.~5g--l and~6d--f) and disappear at $\kappa=0$.
The opening again makes no contribution.
The contribution from the closed end is directed toward the opening and grows in magnitude deeper into the trench (Fig.~\ref{fig:results_flux}h).
The resulting field of the product flux is directed toward the opening and grows in magnitude along the way (Fig.~\ref{fig:results_flux}i).
Since the two species share the same mass and no net mass flux passes through the trench, $j_{x,i}$ is proportional to $\Gamma_{x,i}$ (equation~(\ref{eq:jx})).
Thus, $j_{x,i}$ never reverses direction, whereas the gradient of $Y_{i}$ along $x$ reverses near the closed end, leaving a region that no diffusion--reaction model based on Fick's law can reproduce with a positive diffusivity.

\subsection*{Effect of the abrupt rise in surface reaction on diffusion}
\begin{figure}[t!]
    \centering
    \includegraphics[width=\linewidth]{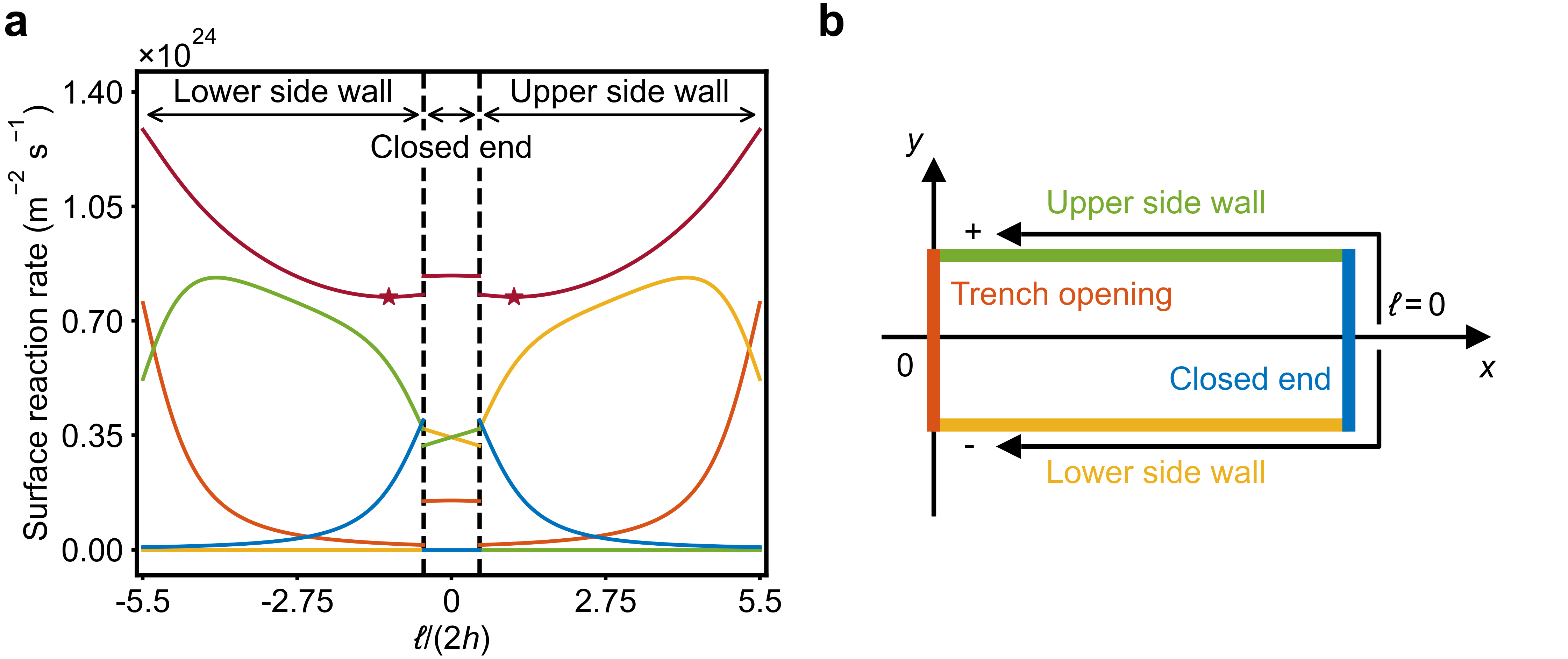}
    \caption{\textbf{Contributions of the individual boundaries to the surface reaction rate.}
    Same case as in Fig.~\ref{fig:results_numberdensity}.
    \textbf{a} Surface reaction rate against $\ell$, the position along the wall measured from the center of the closed end and positive toward the upper side wall, normalized by the trench height $2h$: the resulting rate (red) and the contributions from the trench opening (orange), the upper side wall (green), the lower side wall (yellow) and the closed end (blue).
    Stars, minima of the resulting rate; dashed lines, where the side walls meet the closed end.
    \textbf{b} Schematic of the trench showing $\ell$, with each boundary colored as in \textbf{a}.}
    \label{fig:results_surface_rr}
\end{figure}

The surface reaction rate is a fraction $\kappa$ of the incoming flux of the reactant, and the contribution of each boundary follows in the same way (equations~(\ref{eq:inc_upper})--(\ref{eq:inc_end})).
These contributions and the resulting rate are shown in Fig.~\ref{fig:results_surface_rr}a against the coordinate $\ell$, measured along the wall from the center of the closed end as shown in Fig.~\ref{fig:results_surface_rr}b.
The rate is proportional to the outgoing normal flux of the reactant, which carries the reflected fraction $1-\kappa$ of the same incoming flux.
Along the side walls, the contribution from the opening decreases monotonically toward the closed end, that from the opposite side wall increases and then decreases, and that from the closed end increases monotonically.
Since the two side walls face each other directly, the contribution from the opposite side wall dominates the reaction over most of each side wall except close to the opening and the closed end.
The resulting rate decreases and then increases again along each side wall toward the closed end.
This increase occurs under the influence of the closed-end contribution.
Every contribution changes discontinuously at the corners since the walls meet at a right angle.
In particular, the contribution from the opening undergoes a step increase because only the closed end faces the opening directly.
Thus, the resulting rate jumps at the closed end under the influence of the contribution from the opening.
The increase and discontinuity caused by the direct flux from the opening are well established~\cite{talukdar2018superconformal, cale1990free, cremers2019conformality}, but the influence of this flux on the diffusion has remained unknown.
The present analysis reveals this influence: the fraction of the reactant delivered to the closed end that does not react is reflected, and the closed-end contribution that follows produces the counter-gradient behavior of the reactant.

\subsection*{Counter-gradient behavior as a rarefaction effect}
\begin{figure}[t!]
    \centering
    \includegraphics[width=0.745\linewidth]{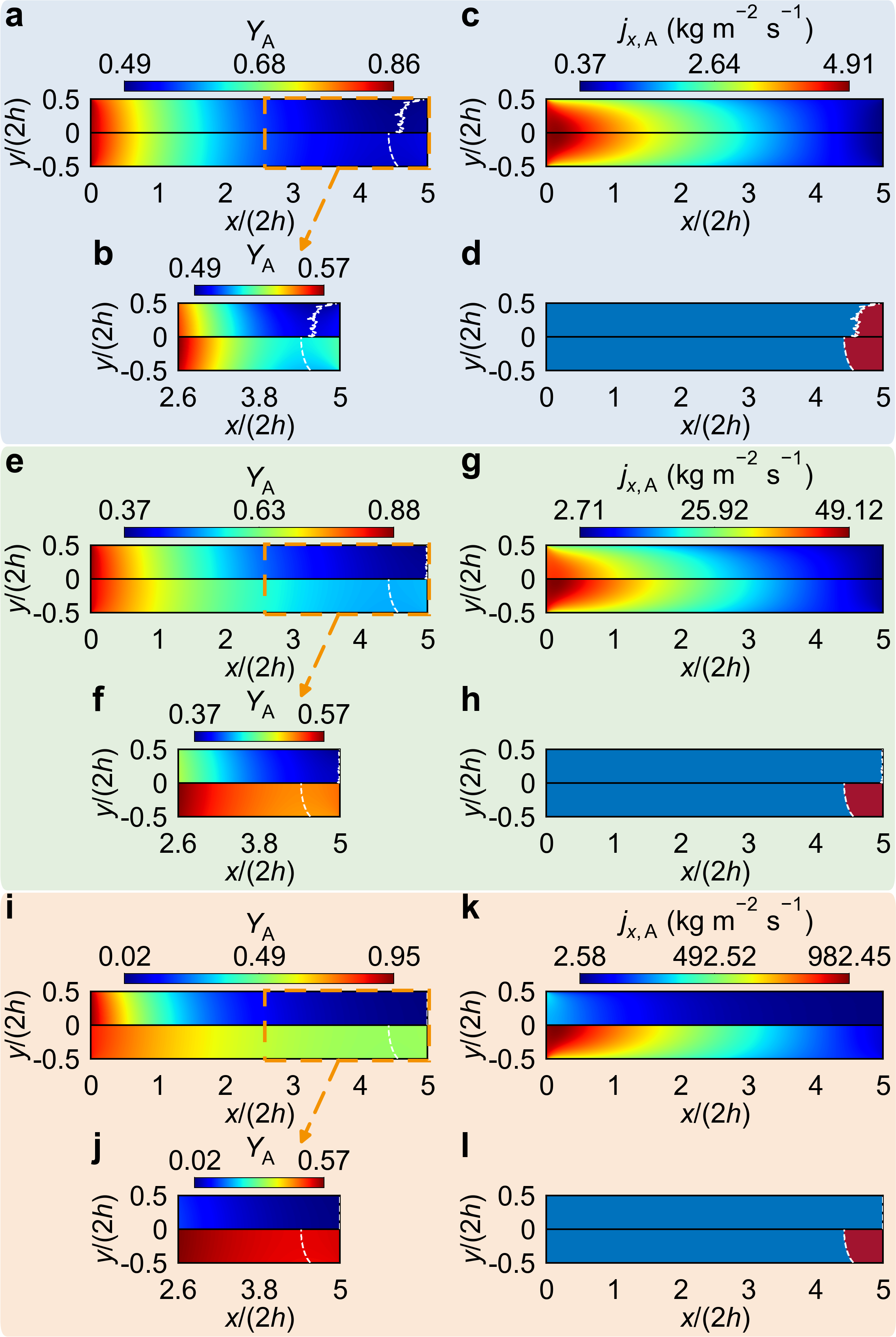}
    \caption{\textbf{Comparison of the flux-based integral solution with the DSMC results for various Knudsen numbers.}
    \textbf{a--d}, \textbf{e--h} and \textbf{i--l} correspond to Knudsen numbers of $10$, $1$ and $0.05$, respectively, at an aspect ratio of $5$ and a reaction probability $\kappa=0.05$.
    The coordinates $x$ and $y$ are normalized by the trench height $2h$.
    Each contour is divided between the DSMC result and the integral solution as in Fig.~\ref{fig:validation_contour}.
    \textbf{a}, \textbf{e}, \textbf{i} Reactant mass fraction $Y_{\mathrm{A}}$.
    \textbf{b}, \textbf{f}, \textbf{j} Zoomed-in view of $Y_{\mathrm{A}}$.
    \textbf{c}, \textbf{g}, \textbf{k} Diffusive mass flux of the reactant along $x$, $j_{x,\mathrm{A}}$.
    \textbf{d}, \textbf{h}, \textbf{l} Counter-gradient region, defined and colored as in Fig.~\ref{fig:validation_contour}.
    The white dashed line marks where $Y_{\mathrm{A}}$ attains its minimum along $x$.
    The orange boxes in \textbf{a}, \textbf{e} and \textbf{i} mark the regions shown in \textbf{b}, \textbf{f} and \textbf{j}.
    }
    \label{fig:kn}
\end{figure}

The effect of $\mathrm{Kn}$ is examined at an aspect ratio of $5$ and $\kappa=0.05$, with $\mathrm{Kn}$ varied over $10$, $1$ and $0.05$ (Fig.~\ref{fig:kn}).
Since the integral solution is obtained in the free-molecular limit, it does not depend on $\mathrm{Kn}$.
For the DSMC results, the minimum of $Y_{\mathrm{A}}$ moves to the closed end as $\mathrm{Kn}$ decreases (Fig.~\ref{fig:kn}a, b, e, f, i, j).
The increase of $Y_{\mathrm{A}}$ beyond this minimum is smaller than in the integral solution at $\mathrm{Kn}=10$, and it disappears for $\mathrm{Kn}\leq1$ because the minimum reaches the closed end.
Unlike $Y_{\mathrm{A}}$, $j_{x,\mathrm{A}}$ is directed toward the closed end at every $\mathrm{Kn}$ (Fig.~\ref{fig:kn}c, g, k).
Correspondingly, the counter-gradient region narrows as $\mathrm{Kn}$ decreases and vanishes for $\mathrm{Kn}\leq1$ (Fig.~\ref{fig:kn}d, h, l).
The deviation of the integral solution from the DSMC results therefore grows as $\mathrm{Kn}$ decreases (Figs.~\ref{fig:validation_contour}, \ref{fig:validation_centerline} and~\ref{fig:kn}).
Thus, the counter-gradient behavior emerges as intermolecular collisions weaken, identifying it as a rarefaction effect.

\subsection*{Counter-gradient region under various conditions}
\begin{figure}[t!]
    \centering
    \includegraphics[width=\linewidth]{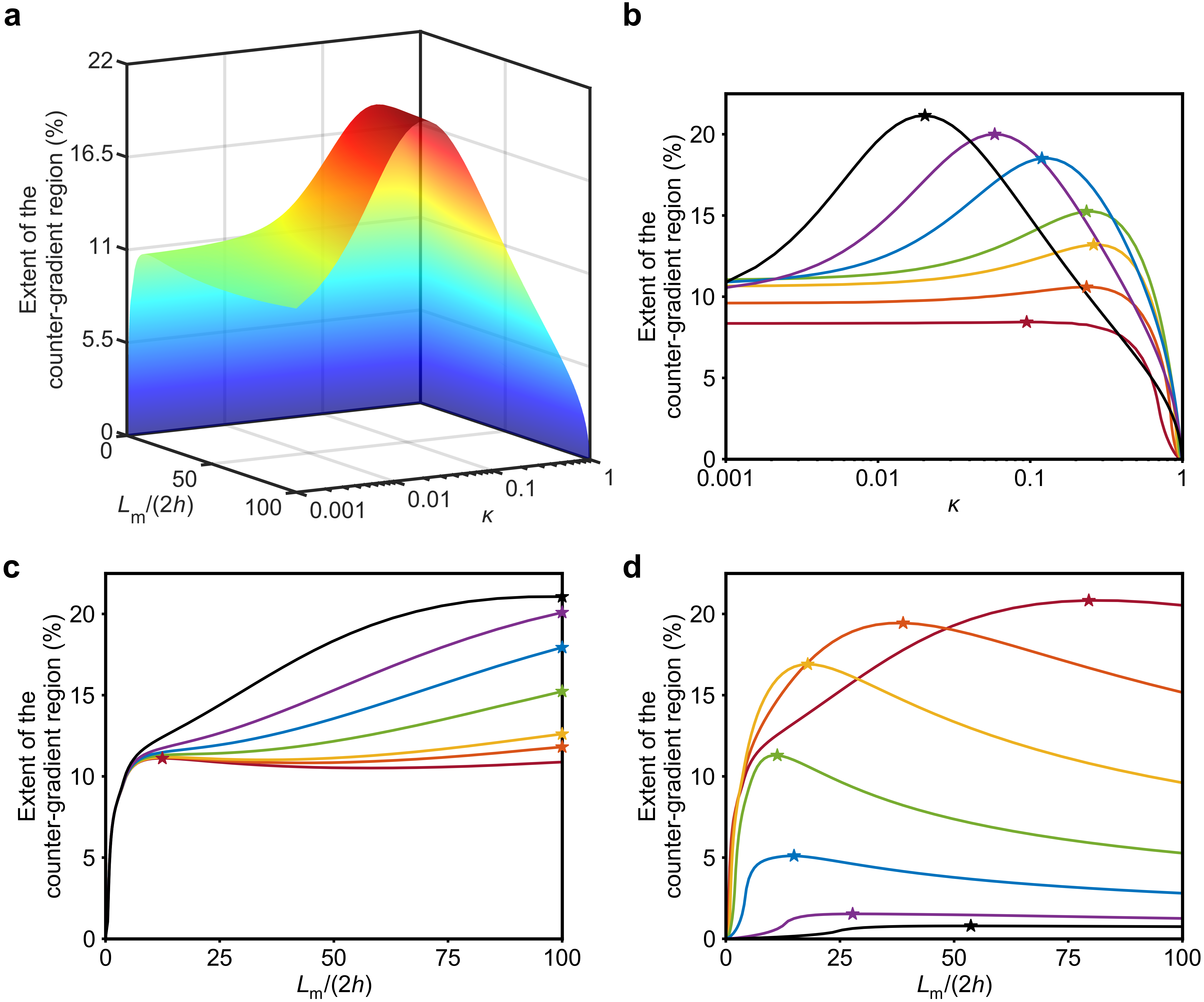}
    \caption{\textbf{Extent of the counter-gradient region over the aspect ratio and the reaction probability.}
    \textbf{a} The extent of the counter-gradient region from the integral solution against the aspect ratio of trench length to height, $L_{\mathrm{m}}/(2h)$, and the reaction probability $\kappa$.
    It is given as the percentage of the trench area where the product of the diffusive mass flux $j_{x,i}$ of species $i$ and the gradient of its mass fraction $Y_{i}$ along $x$ is positive.
    \textbf{b} The extent against $\kappa$ at aspect ratios of $2.5$, $4.1$, $6.2$, $9.3$, $23.4$, $45.7$ and $100$ (red, orange, yellow, green, blue, purple and black curves).
    \textbf{c} The extent against the aspect ratio at $\kappa=0.001$, $0.0016$, $0.0021$, $0.004$, $0.007$, $0.011$ and $0.0235$ (red, orange, yellow, green, blue, purple and black curves).
    \textbf{d} The extent against the aspect ratio at $\kappa=0.03$, $0.09$, $0.26$, $0.6$, $0.85$, $0.96$ and $0.98$ (red, orange, yellow, green, blue, purple and black curves).
    In \textbf{b--d}, a star marks the maximum of each curve.}
    \label{fig:countergradient_area}
\end{figure}

The integral solution further quantifies the extent of the counter-gradient region, the percentage of the trench area it occupies, for $\kappa$ from $0.001$ to $1$ and aspect ratios up to $100$ (Fig.~\ref{fig:countergradient_area}).
Without reaction ($\kappa=0$), the trench contains only the reactant, so the diffusive mass flux vanishes everywhere and no counter-gradient region forms.
As $\kappa$ approaches $1$, the region shrinks, and it vanishes at $\kappa=1$, where no reactant is reflected.
The region therefore forms only when both reaction and reflection occur at the closed end ($0<\kappa<1$; Fig.~\ref{fig:countergradient_area}a).
This region already covers more than 10\% of the trench at an aspect ratio of $4.1$, 15\% at $9.3$ (both at $\kappa=0.23$) and 20\% at $45.7$ ($\kappa=0.06$; Fig.~\ref{fig:countergradient_area}b).
The largest region over the examined range covers 21.2\% of the trench at an aspect ratio of $100$ and $\kappa=0.02$.
At an aspect ratio of $2.5$, the region remains nearly constant between $\kappa=0.001$ and $0.2$.
As the aspect ratio increases, the maximum becomes more pronounced.
The maximum also moves from $\kappa=0.09$ at an aspect ratio of $2.5$ to $\kappa=0.26$ at $6.2$.
It then moves back to $\kappa=0.02$ at an aspect ratio of $100$.

The range of $\kappa$ can be divided into three parts according to how the region changes with the aspect ratio: below $0.004$, from $0.004$ to $0.0235$ and above $0.0235$.
In the first two parts, the curves nearly coincide up to an aspect ratio of about $10$ and separate beyond it (Fig.~\ref{fig:countergradient_area}c).
At $\kappa=0.001$, the region remains nearly constant between 10.5\% and 11.1\% beyond this aspect ratio.
Its maximum of 11.1\% lies at an aspect ratio of $12.4$.
As $\kappa$ increases toward $0.004$, the growth of the region at high aspect ratios becomes more pronounced.
At an aspect ratio of $100$, the region covers 10.9\%, 11.8\% and 12.6\% of the trench at $\kappa=0.001$, $0.0016$ and $0.0021$, respectively.
In the second part, the region always grows with the aspect ratio and therefore reaches its maximum at an aspect ratio of $100$.
Values of $\kappa$ in this part are frequently reported for gas--surface reactions~\cite{cremers2019conformality, chen2023multiscale, ylilammi2018modeling, yang2019experimental, rose2009method, fang2019atomic}.
In the third part, the maximum of each curve decreases as $\kappa$ increases (Fig.~\ref{fig:countergradient_area}d).
The aspect ratio of the maximum first decreases from about $80$ at $\kappa=0.03$ to about $11$ at $\kappa=0.6$.
It then increases again to about $54$ at $\kappa=0.98$.
For $\kappa$ from $0.6$ to $1$, the region shrinks at every aspect ratio.

\section*{Discussion}
We have identified counter-gradient behavior in Knudsen diffusion with a surface reaction.
Deep in the trench, the diffusive mass flux points toward increasing rather than decreasing mass fraction.
For the reactant, the unreacted fraction of the direct flux from the opening---already known to raise the surface reaction rate abruptly at the closed end---is reflected there, and the resulting accumulation produces the counter-gradient behavior.
For the product, by contrast, it arises from the product generated on the side walls.
This behavior requires a surface reaction and a closed end that returns the fraction that does not react there, and weakens as intermolecular collisions become more frequent.
Neither a surface reaction nor a closed end is specific to a trench, so the same behavior can be expected in other confined geometries.
The counter-gradient region grows with the aspect ratio for typical reaction probabilities.
Considering that confined geometries continue to be pushed toward increasingly high aspect ratios~\cite{johnson2014brief, gayle2021tunable, kim2023review}, the counter-gradient behavior identified here will need to be taken into account when describing diffusion within such geometries, particularly deep inside them.

\section*{Methods}\label{sec:Methods}

\subsection*{Derivation of the flux-based integral solution}

The opening is connected to a reservoir at equilibrium: reactant molecules enter from the reservoir, whereas molecules reaching the opening from inside leave the trench.
Molecules that strike a wall without reacting undergo fully diffuse reflection, and all of the product is emitted diffusely.
As every boundary has zero mean velocity, the molecules of species $i$ leaving boundary $b$ follow a Maxwellian velocity distribution of number density $n_{0,i}^{b}$,
\begin{equation}
f_i^{b} = n_{0,i}^{b}\,\frac{\beta}{\pi}\,\exp(-\beta\,c^{2}).
\label{eq:dist}
\end{equation}
This distribution is expressed in polar coordinates $(c,\theta)$, with $c$ the speed and $\theta$ the direction angle.
Here, $\beta = 1/(2RT)$ with $R$ the specific gas constant and $T$ the temperature.
The contributions of each boundary $b$ to the number density and the molecular fluxes at a point inside the trench are then obtained as follows:
\begin{align}
n_i^{b} &= \int_{\theta_1}^{\theta_2}\!\!\int_{0}^{\infty} f_i^{b}\,c\,\mathrm{d}c\,\mathrm{d}\theta, \label{eq:mom_n}\\
\Gamma_{x,i}^{b} &= \int_{\theta_1}^{\theta_2}\!\!\int_{0}^{\infty} c_{x}\, f_i^{b}\,c\,\mathrm{d}c\,\mathrm{d}\theta, \label{eq:mom_gx}\\
\Gamma_{y,i}^{b} &= \int_{\theta_1}^{\theta_2}\!\!\int_{0}^{\infty} c_{y}\, f_i^{b}\,c\,\mathrm{d}c\,\mathrm{d}\theta, \label{eq:mom_gy}
\end{align}
where $c_{x} = c\cos\theta$ and $c_{y} = c\sin\theta$.
Here, $\theta_1$ and $\theta_2$ are the angles from the point to the two ends of each boundary.

The edges of the opening are located at $(0,h)$ and $(0,-h)$; hence $\theta_1 = \arctan[(y-h)/x]$ and $\theta_2 = \arctan[(y+h)/x]$.
Since the reservoir is at equilibrium, $n_{0,i}^{\mathrm{open}}$ is constant along the opening.
Evaluating the integrals over this range then gives
\begin{align}
n_i^{\mathrm{open}} &= \frac{n_{0,i}^{\mathrm{open}}}{2\pi}(\theta_2-\theta_1), \label{eq:open_n}\\
\Gamma_{x,i}^{\mathrm{open}} &= \frac{n_{0,i}^{\mathrm{open}}}{4\sqrt{\pi\beta}}(\sin\theta_2-\sin\theta_1), \label{eq:open_gx}\\
\Gamma_{y,i}^{\mathrm{open}} &= \frac{n_{0,i}^{\mathrm{open}}}{4\sqrt{\pi\beta}}(\cos\theta_1-\cos\theta_2). \label{eq:open_gy}
\end{align}
Even though $n_{0,i}^{\mathrm{open}}$ is constant, the wall number densities vary along the side walls and the closed end.
Accordingly, the integrals in equations~(\ref{eq:mom_n})--(\ref{eq:mom_gy}) cannot be evaluated in closed form for these boundaries.
After the integration over the speed $c$, it is more convenient to integrate over the wall coordinate $s$ rather than $\theta$.
The integration is carried out from $s=0$ to $s=L_{\mathrm{m}}$ for the side walls and from $s=-h$ to $s=h$ for the closed end.
This yields, for the upper side wall,
\begin{align}
n_i^{\mathrm{upper}}(x,y) &= \frac{h-y}{2\pi}\int_{0}^{L_{\mathrm{m}}}\frac{n_{0,i}^{\mathrm{upper}}(s)}{(x-s)^2+(h-y)^2}\,\mathrm{d}s, \label{eq:upper_n}\\
\Gamma_{x,i}^{\mathrm{upper}}(x,y) &= \frac{h-y}{4\sqrt{\pi\beta}}\int_{0}^{L_{\mathrm{m}}}\frac{n_{0,i}^{\mathrm{upper}}(s)\,(x-s)}{[(x-s)^2+(h-y)^2]^{3/2}}\,\mathrm{d}s, \label{eq:upper_gx}\\
\Gamma_{y,i}^{\mathrm{upper}}(x,y) &= -\frac{(h-y)^2}{4\sqrt{\pi\beta}}\int_{0}^{L_{\mathrm{m}}}\frac{n_{0,i}^{\mathrm{upper}}(s)}{[(x-s)^2+(h-y)^2]^{3/2}}\,\mathrm{d}s, \label{eq:upper_gy}
\end{align}
for the lower side wall,
\begin{align}
n_i^{\mathrm{lower}}(x,y) &= \frac{y+h}{2\pi}\int_{0}^{L_{\mathrm{m}}}\frac{n_{0,i}^{\mathrm{lower}}(s)}{(x-s)^2+(y+h)^2}\,\mathrm{d}s, \label{eq:lower_n}\\
\Gamma_{x,i}^{\mathrm{lower}}(x,y) &= \frac{y+h}{4\sqrt{\pi\beta}}\int_{0}^{L_{\mathrm{m}}}\frac{n_{0,i}^{\mathrm{lower}}(s)\,(x-s)}{[(x-s)^2+(y+h)^2]^{3/2}}\,\mathrm{d}s, \label{eq:lower_gx}\\
\Gamma_{y,i}^{\mathrm{lower}}(x,y) &= \frac{(y+h)^2}{4\sqrt{\pi\beta}}\int_{0}^{L_{\mathrm{m}}}\frac{n_{0,i}^{\mathrm{lower}}(s)}{[(x-s)^2+(y+h)^2]^{3/2}}\,\mathrm{d}s, \label{eq:lower_gy}
\end{align}
and for the closed end,
\begin{align}
n_i^{\mathrm{end}}(x,y) &= \frac{L_{\mathrm{m}}-x}{2\pi}\int_{-h}^{h}\frac{n_{0,i}^{\mathrm{end}}(s)}{(L_{\mathrm{m}}-x)^2+(y-s)^2}\,\mathrm{d}s, \label{eq:end_n}\\
\Gamma_{x,i}^{\mathrm{end}}(x,y) &= -\frac{(L_{\mathrm{m}}-x)^2}{4\sqrt{\pi\beta}}\int_{-h}^{h}\frac{n_{0,i}^{\mathrm{end}}(s)}{[(L_{\mathrm{m}}-x)^2+(y-s)^2]^{3/2}}\,\mathrm{d}s, \label{eq:end_gx}\\
\Gamma_{y,i}^{\mathrm{end}}(x,y) &= \frac{L_{\mathrm{m}}-x}{4\sqrt{\pi\beta}}\int_{-h}^{h}\frac{n_{0,i}^{\mathrm{end}}(s)\,(y-s)}{[(L_{\mathrm{m}}-x)^2+(y-s)^2]^{3/2}}\,\mathrm{d}s. \label{eq:end_gy}
\end{align}

The integrals of each wall contribution in equations~(\ref{eq:upper_n})--(\ref{eq:end_gy}) are evaluated by numerical integration.
However, the denominators of the integrands become zero on the wall, and two difficulties follow from this singularity.
First, the singularity makes the numerical integration inaccurate near the wall.
To reduce the order of the singularity, singularity subtraction is used: the wall number density is split as $n_{0,i}^{b}(s)=[\,n_{0,i}^{b}(s)-n_{0,i}^{b}(x)\,]+n_{0,i}^{b}(x)$ for the upper and lower side walls and as $n_{0,i}^{b}(s)=[\,n_{0,i}^{b}(s)-n_{0,i}^{b}(y)\,]+n_{0,i}^{b}(y)$ for the closed end~\cite{ying2006high}.
As a result, equations~(\ref{eq:upper_n})--(\ref{eq:end_gy}) become
\begin{align}
n_i^{\mathrm{upper}}(x,y) &= \frac{n_{0,i}^{\mathrm{upper}}(x)}{2\pi}\!\left[\arctan\!\frac{x}{h-y}-\arctan\!\frac{x-L_{\mathrm{m}}}{h-y}\right] \nonumber\\
& + \frac{h-y}{2\pi}\!\int_{0}^{L_{\mathrm{m}}}\!\frac{n_{0,i}^{\mathrm{upper}}(s)-n_{0,i}^{\mathrm{upper}}(x)}{(x-s)^2+(h-y)^2}\,\mathrm{d}s, \label{eq:upper_n_dec}\\
\Gamma_{x,i}^{\mathrm{upper}}(x,y) &= \frac{h-y}{4\sqrt{\pi\beta}}\,n_{0,i}^{\mathrm{upper}}(x)\!\left[\frac{1}{\sqrt{(x-L_{\mathrm{m}})^2+(h-y)^2}}-\frac{1}{\sqrt{x^2+(h-y)^2}}\right] \nonumber\\
& +\frac{h-y}{4\sqrt{\pi\beta}}\!\int_{0}^{L_{\mathrm{m}}}\!\frac{(x-s)\,[\,n_{0,i}^{\mathrm{upper}}(s)-n_{0,i}^{\mathrm{upper}}(x)\,]}{[(x-s)^2+(h-y)^2]^{3/2}}\,\mathrm{d}s, \label{eq:upper_gx_dec}\\
\Gamma_{y,i}^{\mathrm{upper}}(x,y) &= -\frac{n_{0,i}^{\mathrm{upper}}(x)}{4\sqrt{\pi\beta}}\!\left[\frac{x}{\sqrt{x^2+(h-y)^2}}-\frac{x-L_{\mathrm{m}}}{\sqrt{(x-L_{\mathrm{m}})^2+(h-y)^2}}\right] \nonumber\\
& -\frac{(h-y)^2}{4\sqrt{\pi\beta}}\!\int_{0}^{L_{\mathrm{m}}}\!\frac{n_{0,i}^{\mathrm{upper}}(s)-n_{0,i}^{\mathrm{upper}}(x)}{[(x-s)^2+(h-y)^2]^{3/2}}\,\mathrm{d}s, \label{eq:upper_gy_dec}
\end{align}
for the upper side wall,
\begin{align}
n_i^{\mathrm{lower}}(x,y) &= \frac{n_{0,i}^{\mathrm{lower}}(x)}{2\pi}\!\left[\arctan\!\frac{x}{y+h}-\arctan\!\frac{x-L_{\mathrm{m}}}{y+h}\right] \nonumber\\
& + \frac{y+h}{2\pi}\!\int_{0}^{L_{\mathrm{m}}}\!\frac{n_{0,i}^{\mathrm{lower}}(s)-n_{0,i}^{\mathrm{lower}}(x)}{(x-s)^2+(y+h)^2}\,\mathrm{d}s, \label{eq:lower_n_dec}\\
\Gamma_{x,i}^{\mathrm{lower}}(x,y) &= \frac{y+h}{4\sqrt{\pi\beta}}\,n_{0,i}^{\mathrm{lower}}(x)\!\left[\frac{1}{\sqrt{(x-L_{\mathrm{m}})^2+(y+h)^2}}-\frac{1}{\sqrt{x^2+(y+h)^2}}\right] \nonumber\\
& +\frac{y+h}{4\sqrt{\pi\beta}}\!\int_{0}^{L_{\mathrm{m}}}\!\frac{(x-s)\,[\,n_{0,i}^{\mathrm{lower}}(s)-n_{0,i}^{\mathrm{lower}}(x)\,]}{[(x-s)^2+(y+h)^2]^{3/2}}\,\mathrm{d}s, \label{eq:lower_gx_dec}\\
\Gamma_{y,i}^{\mathrm{lower}}(x,y) &= \frac{n_{0,i}^{\mathrm{lower}}(x)}{4\sqrt{\pi\beta}}\!\left[\frac{x}{\sqrt{x^2+(y+h)^2}}-\frac{x-L_{\mathrm{m}}}{\sqrt{(x-L_{\mathrm{m}})^2+(y+h)^2}}\right] \nonumber\\
& +\frac{(y+h)^2}{4\sqrt{\pi\beta}}\!\int_{0}^{L_{\mathrm{m}}}\!\frac{n_{0,i}^{\mathrm{lower}}(s)-n_{0,i}^{\mathrm{lower}}(x)}{[(x-s)^2+(y+h)^2]^{3/2}}\,\mathrm{d}s, \label{eq:lower_gy_dec}
\end{align}
for the lower side wall, and
\begin{align}
n_i^{\mathrm{end}}(x,y) &= \frac{n_{0,i}^{\mathrm{end}}(y)}{2\pi}\!\left[\arctan\!\frac{y+h}{L_{\mathrm{m}}-x}-\arctan\!\frac{y-h}{L_{\mathrm{m}}-x}\right] \nonumber\\
& + \frac{L_{\mathrm{m}}-x}{2\pi}\!\int_{-h}^{h}\!\frac{n_{0,i}^{\mathrm{end}}(s)-n_{0,i}^{\mathrm{end}}(y)}{(L_{\mathrm{m}}-x)^2+(y-s)^2}\,\mathrm{d}s, \label{eq:end_n_dec}\\
\Gamma_{x,i}^{\mathrm{end}}(x,y) &= -\frac{n_{0,i}^{\mathrm{end}}(y)}{4\sqrt{\pi\beta}}\!\left[\frac{y+h}{\sqrt{(L_{\mathrm{m}}-x)^2+(y+h)^2}}-\frac{y-h}{\sqrt{(L_{\mathrm{m}}-x)^2+(y-h)^2}}\right] \nonumber\\
& -\frac{(L_{\mathrm{m}}-x)^2}{4\sqrt{\pi\beta}}\!\int_{-h}^{h}\!\frac{n_{0,i}^{\mathrm{end}}(s)-n_{0,i}^{\mathrm{end}}(y)}{[(L_{\mathrm{m}}-x)^2+(y-s)^2]^{3/2}}\,\mathrm{d}s, \label{eq:end_gx_dec}\\
\Gamma_{y,i}^{\mathrm{end}}(x,y) &= \frac{L_{\mathrm{m}}-x}{4\sqrt{\pi\beta}}\,n_{0,i}^{\mathrm{end}}(y)\!\left[\frac{1}{\sqrt{(L_{\mathrm{m}}-x)^2+(y-h)^2}}-\frac{1}{\sqrt{(L_{\mathrm{m}}-x)^2+(y+h)^2}}\right] \nonumber\\
& +\frac{L_{\mathrm{m}}-x}{4\sqrt{\pi\beta}}\!\int_{-h}^{h}\!\frac{(y-s)\,[\,n_{0,i}^{\mathrm{end}}(s)-n_{0,i}^{\mathrm{end}}(y)\,]}{[(L_{\mathrm{m}}-x)^2+(y-s)^2]^{3/2}}\,\mathrm{d}s \label{eq:end_gy_dec}
\end{align}
for the closed end.
Second, the integrands are still singular on the wall itself, and the contributions there take their limiting values,
\begin{align}
n_i^{\mathrm{upper}}(x,h) &= \tfrac12 n_{0,i}^{\mathrm{upper}}(x), \label{eq:upper_n_wall}\\
\Gamma_{x,i}^{\mathrm{upper}}(x,h) &= 0, \label{eq:upper_gx_wall}\\
\Gamma_{y,i}^{\mathrm{upper}}(x,h) &= -\frac{n_{0,i}^{\mathrm{upper}}(x)}{2\sqrt{\pi\beta}}, \label{eq:upper_gy_wall}\\
n_i^{\mathrm{lower}}(x,-h) &= \tfrac12 n_{0,i}^{\mathrm{lower}}(x), \label{eq:lower_n_wall}\\
\Gamma_{x,i}^{\mathrm{lower}}(x,-h) &= 0, \label{eq:lower_gx_wall}\\
\Gamma_{y,i}^{\mathrm{lower}}(x,-h) &= +\frac{n_{0,i}^{\mathrm{lower}}(x)}{2\sqrt{\pi\beta}}, \label{eq:lower_gy_wall}\\
n_i^{\mathrm{end}}(L_{\mathrm{m}},y) &= \tfrac12 n_{0,i}^{\mathrm{end}}(y), \label{eq:end_n_wall}\\
\Gamma_{x,i}^{\mathrm{end}}(L_{\mathrm{m}},y) &= -\frac{n_{0,i}^{\mathrm{end}}(y)}{2\sqrt{\pi\beta}}, \label{eq:end_gx_wall}\\
\Gamma_{y,i}^{\mathrm{end}}(L_{\mathrm{m}},y) &= 0. \label{eq:end_gy_wall}
\end{align}
Each limiting value holds on the corresponding wall only.
At a corner the two walls meet at a right angle, and the value depends on which wall the point is approached along.
For example, $\Gamma_{x,i}^{\mathrm{upper}}$ is zero on the upper side wall (equation~(\ref{eq:upper_gx_wall})) but is not zero on the closed end even at the same corner (equation~(\ref{eq:upper_gx_dec})).
Thus, the corner is excluded from the evaluation: the fields are evaluated at cell centers and the wall number densities at the midpoints of equal segments along each wall.

The wall contributions in equations~(\ref{eq:upper_n_dec})--(\ref{eq:end_gy_dec}) are expressed in terms of $n_{0,i}^{b}$, which remain unknown.
These unknowns are obtained by an iterative procedure based on the no-penetration condition, which relates the incoming and outgoing normal fluxes by setting their sum to zero~\cite{cai2020highly}.
In the absence of intermolecular collisions, the incoming normal flux is the sum of the contributions reaching a wall from the opening and the other walls,
\begin{align}
\Gamma_{y,i}^{\mathrm{inc,upper}}(x) &= \Gamma_{y,i}^{\mathrm{open}}(x,h) + \Gamma_{y,i}^{\mathrm{lower}}(x,h) + \Gamma_{y,i}^{\mathrm{end}}(x,h), \label{eq:inc_upper}\\
\Gamma_{y,i}^{\mathrm{inc,lower}}(x) &= \Gamma_{y,i}^{\mathrm{open}}(x,-h) + \Gamma_{y,i}^{\mathrm{upper}}(x,-h) + \Gamma_{y,i}^{\mathrm{end}}(x,-h), \label{eq:inc_lower}\\
\Gamma_{x,i}^{\mathrm{inc,end}}(y) &= \Gamma_{x,i}^{\mathrm{open}}(L_{\mathrm{m}},y) + \Gamma_{x,i}^{\mathrm{upper}}(L_{\mathrm{m}},y) + \Gamma_{x,i}^{\mathrm{lower}}(L_{\mathrm{m}},y). \label{eq:inc_end}
\end{align}
Each term on the right-hand side follows from equations~(\ref{eq:open_gx}), (\ref{eq:open_gy}), (\ref{eq:upper_gx_dec}), (\ref{eq:upper_gy_dec}), (\ref{eq:lower_gx_dec}), (\ref{eq:lower_gy_dec}) and~(\ref{eq:end_gy_dec}).
Then the outgoing normal flux is obtained from this incoming flux with the opposite sign under the no-penetration condition.
The surface reaction modifies this outgoing flux: a fraction $\kappa$ of the incoming reactant leaves as product and the remaining fraction $1-\kappa$ as reactant.
The incoming product does not take part in the reaction, so it carries no factor of $\kappa$.
Rearranging equations~(\ref{eq:upper_gy_wall}), (\ref{eq:lower_gy_wall}) and~(\ref{eq:end_gx_wall}) expresses the unknown $n_{0,i}^{b}$ in terms of the outgoing normal flux.
Combining this with the surface reaction gives
\begin{align}
n_{0,\mathrm{A}}^{\mathrm{upper}}(x) &= 2\sqrt{\pi\beta}\,(1-\kappa)\,\Gamma_{y,\mathrm{A}}^{\mathrm{inc,upper}}(x), \label{eq:n0_upper_A}\\
n_{0,\mathrm{B}}^{\mathrm{upper}}(x) &= 2\sqrt{\pi\beta}\,\big[\kappa\,\Gamma_{y,\mathrm{A}}^{\mathrm{inc,upper}}(x) + \Gamma_{y,\mathrm{B}}^{\mathrm{inc,upper}}(x)\big], \label{eq:n0_upper_B}\\
n_{0,\mathrm{A}}^{\mathrm{lower}}(x) &= -2\sqrt{\pi\beta}\,(1-\kappa)\,\Gamma_{y,\mathrm{A}}^{\mathrm{inc,lower}}(x), \label{eq:n0_lower_A}\\
n_{0,\mathrm{B}}^{\mathrm{lower}}(x) &= -2\sqrt{\pi\beta}\,\big[\kappa\,\Gamma_{y,\mathrm{A}}^{\mathrm{inc,lower}}(x) + \Gamma_{y,\mathrm{B}}^{\mathrm{inc,lower}}(x)\big], \label{eq:n0_lower_B}\\
n_{0,\mathrm{A}}^{\mathrm{end}}(y) &= 2\sqrt{\pi\beta}\,(1-\kappa)\,\Gamma_{x,\mathrm{A}}^{\mathrm{inc,end}}(y), \label{eq:n0_end_A}\\
n_{0,\mathrm{B}}^{\mathrm{end}}(y) &= 2\sqrt{\pi\beta}\,\big[\kappa\,\Gamma_{x,\mathrm{A}}^{\mathrm{inc,end}}(y) + \Gamma_{x,\mathrm{B}}^{\mathrm{inc,end}}(y)\big]. \label{eq:n0_end_B}
\end{align}
Initial estimates of the wall number densities are obtained with the contribution from the opening alone; these estimates are then used to recompute the incoming flux and update the wall number densities, and the cycle repeats until the wall number densities no longer change between successive iterations in double precision.
The trench height is discretized into 201 cells so that a row of cell centers lies on the centerline.
The depth is discretized into $200L_{\mathrm{m}}/(2h)+1$ cells.
The wall segments follow the same discretization.
The extent of the counter-gradient region changes by less than 0.434\% of its value when the number of cells is increased to 401 across the trench height and $400L_{\mathrm{m}}/(2h)+1$ along the depth for aspect ratios of 1, 3 and 5 at $\kappa=0.05$.

\subsection*{Setup of the direct simulation Monte Carlo}

We validate the flux-based integral solution against the DSMC code SPARTA, developed by Sandia National Laboratories~\cite{plimpton2019direct}.
By symmetry about the centerline, a specular reflection condition is imposed at $y=0$ and half of the trench is simulated.
Intermolecular collisions are treated with the variable soft sphere (VSS) model, with a reference diameter of $4.11\times10^{-10}~\mathrm{m}$, a viscosity index of $0.74$, a reference temperature of $273.15~\mathrm{K}$ and a scattering parameter of $1.36$~\cite{bird1994molecular}.
The cell size and time step are set from the most collisional case, $\mathrm{Kn}=0.05$.
Half of the trench height is discretized into 80 cells.
The depth is discretized into 160, 480 and 800 cells for aspect ratios of 1, 3 and 5.
These numbers are chosen to make the cell size about one-eighth of the mean free path.
The time step of $6.9\times10^{-14}~\mathrm{s}$ is one-eightieth of the mean collision time, so a molecule at the mean thermal speed crosses about one-tenth of a cell per step.
The same cell size and time step are used at every aspect ratio and Knudsen number, and each cell holds about 1000 particles.
Once a steady state is reached, statistics are accumulated over 310,000 time steps for each of four statistically independent realizations.
The fields $n_{i}$, $\Gamma_{x,i}$ and $\Gamma_{y,i}$ are averaged over these realizations, and $Y_i$, $j_{x,i}$ and $j_{y,i}$ then follow from equations~(\ref{eq:Y})--(\ref{eq:jy}).

\section*{Data availability}
The data generated in this study will be deposited in figshare and made publicly accessible upon publication.

\section*{Code availability}
The Python code for the flux-based integral solution is available on GitHub (\url{https://github.com/Taegeun-Kim1007/Counter-gradient-behavior-induced-by-a-surface-reaction-in-Knudsen-diffusion}) and archived on Zenodo (\url{https://doi.org/10.5281/zenodo.24729832}).

\section*{Author contributions}
\textbf{Taegeun Kim:} Conceptualization, Methodology, Investigation, Visualization, Writing -- original draft, Writing -- review \& editing. \textbf{Sangseung Lee:} Conceptualization, Supervision, Writing -- original draft, Writing -- review \& editing. \textbf{Donghyun You:} Conceptualization, Funding acquisition, Supervision, Writing -- original draft, Writing -- review \& editing.

\section*{Competing interests}
The authors declare no competing interests.

\clearpage

\clearpage

\clearpage

\clearpage

\clearpage

\clearpage

\clearpage

\clearpage

\end{document}

\noindent{\LARGE \textbf{Supplementary Information for:}\\[4pt]{Counter-gradient behavior induced by a surface reaction in Knudsen diffusion}
\par}

\vspace{8pt}
\noindent
\textbf{Taegeun Kim$^{1}$, Sangseung Lee$^{2}$, Donghyun You$^{1}$}\\
$^{1}$Department of Mechanical Engineering, Pohang University of Science and Technology, Pohang, Republic of Korea\\
$^{2}$Department of Mechanical Engineering, Inha University, Incheon, Republic of Korea\\
Correspondence: \texttt{sangseunglee@inha.ac.kr}; \texttt{dhyou@postech.ac.kr}

\vspace{10pt}
\noindent\textbf{Contents}
\begin{itemize}
  \setlength{\itemsep}{0.25em}
  \setlength{\parskip}{0pt}
  \item Supplementary Figures 1--6
\end{itemize}

\clearpage
\section*{Supplementary Figures}
\begin{figure}[!ht]
    \centering
    \includegraphics[width=0.98\linewidth]{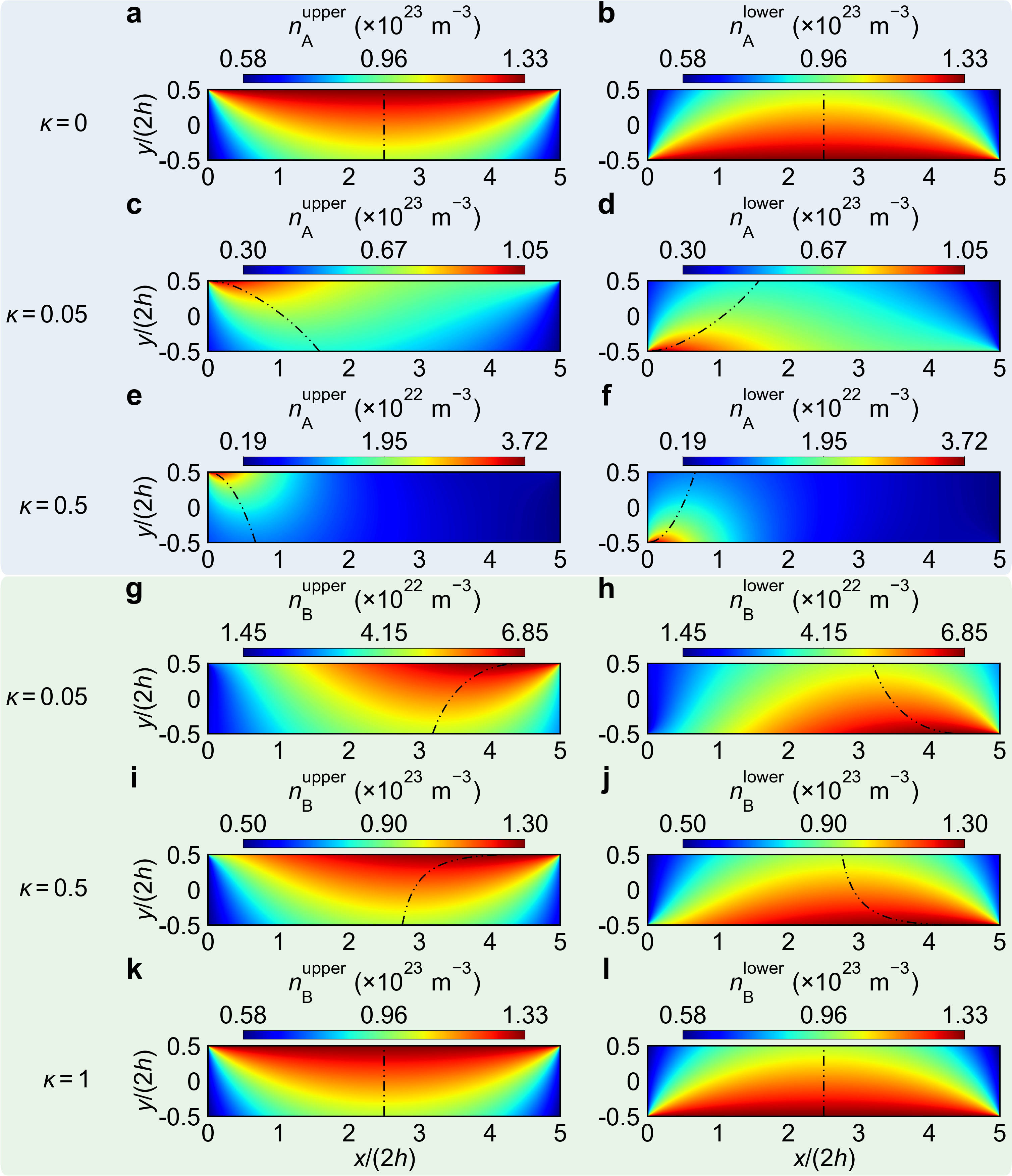}
    \caption{\textbf{Side wall contributions to the number densities for various reaction probabilities.}
    The contributions from the integral solution are shown at an aspect ratio of $5$.
    The coordinates $x$ and $y$ are normalized by the trench height $2h$.
    Each contribution is written as $n_{i}^{b}$: the superscript $b$ is the upper or lower side wall; the subscript $i$ is the reactant $\mathrm{A}$ or the product $\mathrm{B}$.
    \textbf{a}, \textbf{b} $n_{\mathrm{A}}^{\mathrm{upper}}$ and $n_{\mathrm{A}}^{\mathrm{lower}}$ at $\kappa=0$; \textbf{c}, \textbf{d} at $\kappa=0.05$; \textbf{e}, \textbf{f} at $\kappa=0.5$.
    \textbf{g}, \textbf{h} $n_{\mathrm{B}}^{\mathrm{upper}}$ and $n_{\mathrm{B}}^{\mathrm{lower}}$ at $\kappa=0.05$; \textbf{i}, \textbf{j} at $\kappa=0.5$; \textbf{k}, \textbf{l} at $\kappa=1$.
    Each row is labeled with its value of $\kappa$.
    Dot-dot-dashed lines, maxima of the side wall contributions.
    }
\end{figure}

\clearpage
\begin{figure}[!ht]
    \centering
    \includegraphics[width=\linewidth]{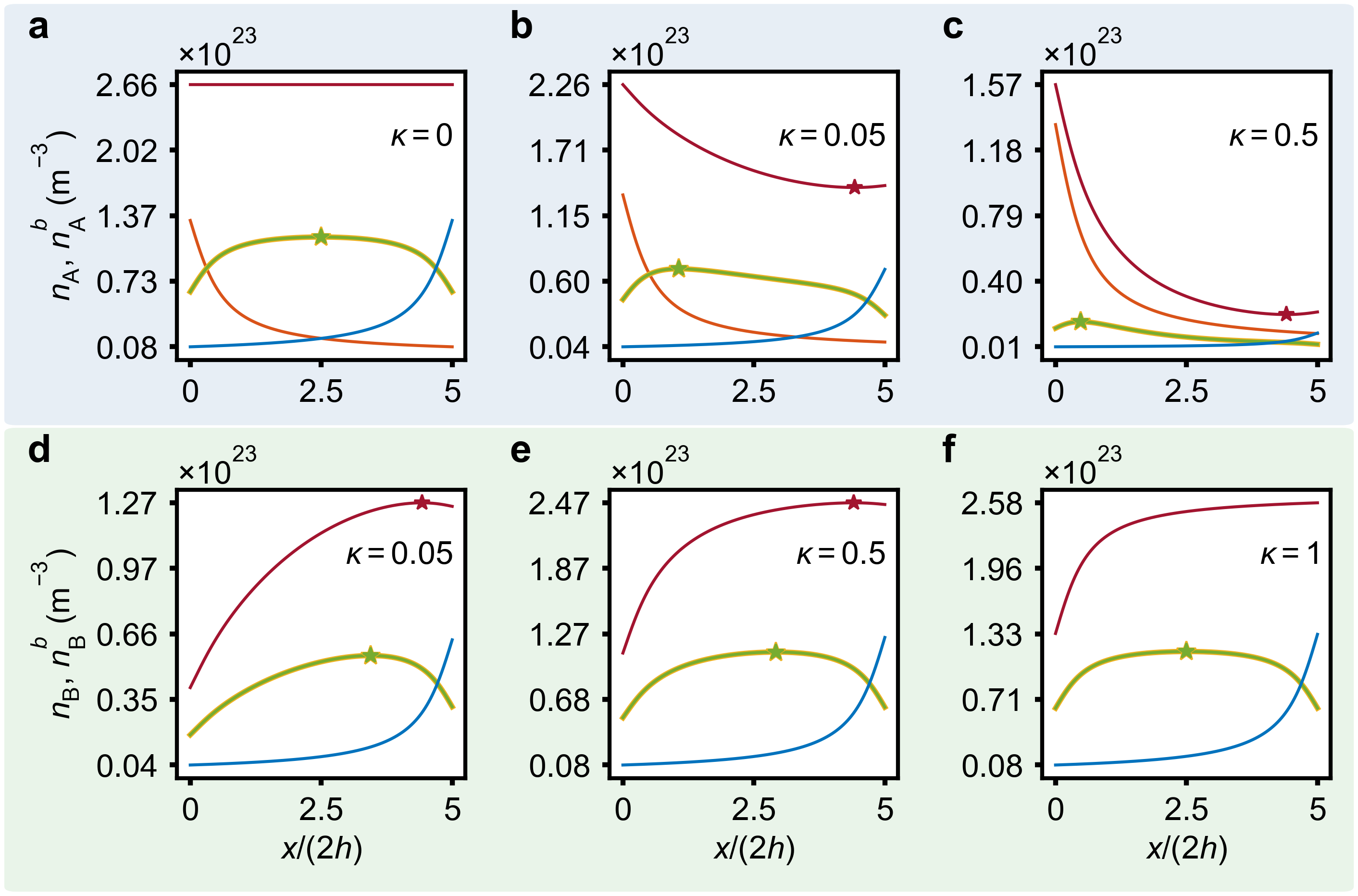}
    \caption{\textbf{Contributions of the individual boundaries to the number densities along the centerline for various reaction probabilities.}
    The contributions from the integral solution are shown along the centerline ($y=0$) at an aspect ratio of $5$.
    The coordinate $x$ is normalized by the trench height $2h$.
    The resulting number density is written as $n_{i}$ and each contribution as $n_{i}^{b}$: the superscript $b$ is the trench opening, the upper or lower side wall or the closed end; the subscript $i$ is the reactant $\mathrm{A}$ or the product $\mathrm{B}$.
    \textbf{a--c} $n_{\mathrm{A}}$ and $n_{\mathrm{A}}^{b}$ at reaction probabilities $\kappa=0$, $0.05$ and $0.5$.
    \textbf{d--f} $n_{\mathrm{B}}$ and $n_{\mathrm{B}}^{b}$ at $\kappa=0.05$, $0.5$ and $1$.
    Red, the resulting number density; orange, the contribution from the opening; green, the upper side wall; yellow, the lower side wall; blue, the closed end.
    The opening does not contribute to the product.
    The upper and lower side wall contributions coincide along the centerline.
    Stars, the maxima of the side wall contributions and the minimum of $n_{\mathrm{A}}$ or maximum of $n_{\mathrm{B}}$.
    Each star takes the color of its curve.
    }
\end{figure}

\clearpage
\begin{figure}[!ht]
    \centering
    \includegraphics[width=\linewidth]{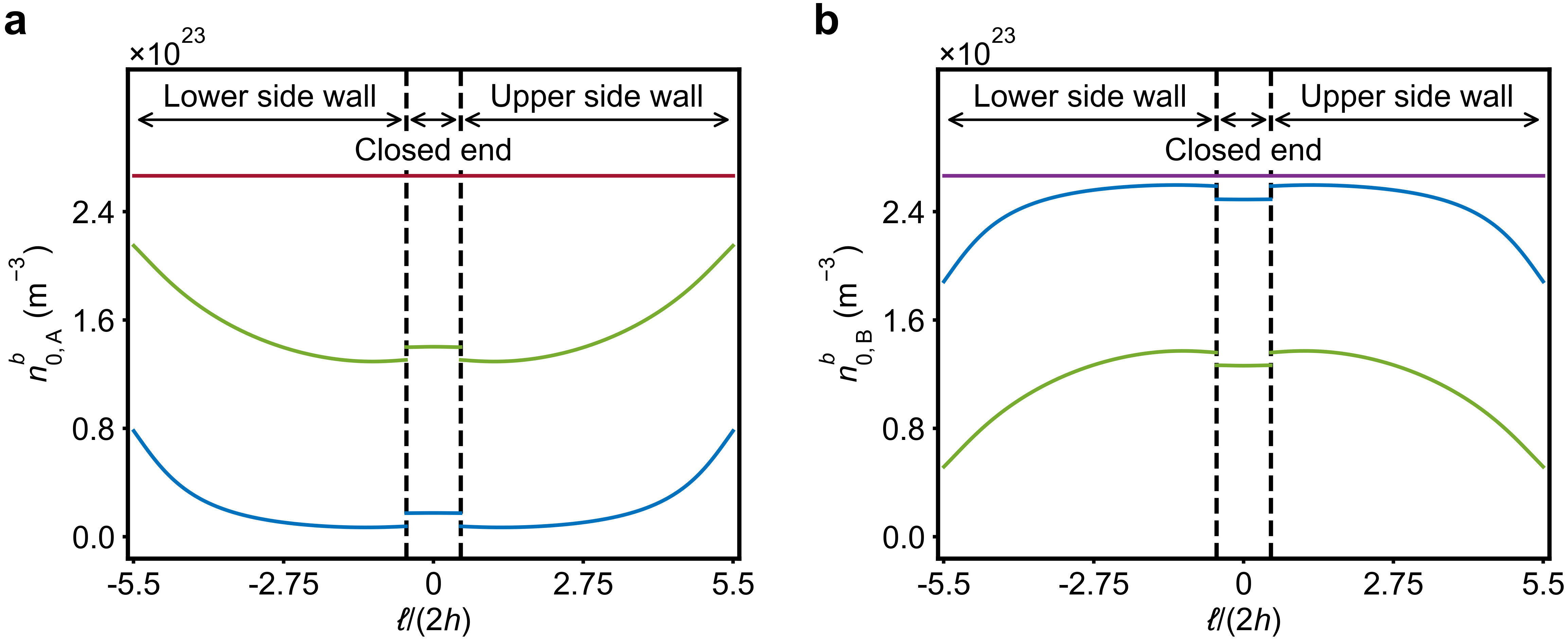}
    \caption{\textbf{Wall number densities for various reaction probabilities.}
    The wall number densities from the integral solution are shown at an aspect ratio of $5$ against $\ell$, the position along the wall measured from the center of the closed end and positive toward the upper side wall, normalized by the trench height $2h$.
    Each wall number density is written as $n_{0,i}^{b}$, the number density of the molecules leaving wall $b$: the superscript $b$ is the upper or lower side wall or the closed end; the subscript $i$ is the reactant $\mathrm{A}$ or the product $\mathrm{B}$.
    \textbf{a} $n_{0,\mathrm{A}}^{b}$ at reaction probabilities $\kappa=0$ (red), $0.05$ (green) and $0.5$ (blue).
    \textbf{b} $n_{0,\mathrm{B}}^{b}$ at $\kappa=0.05$ (green), $0.5$ (blue) and $1$ (purple).
    Dashed lines, where the side walls meet the closed end.
    }
\end{figure}

\clearpage
\begin{figure}[!ht]
    \centering
    \includegraphics[width=\linewidth]{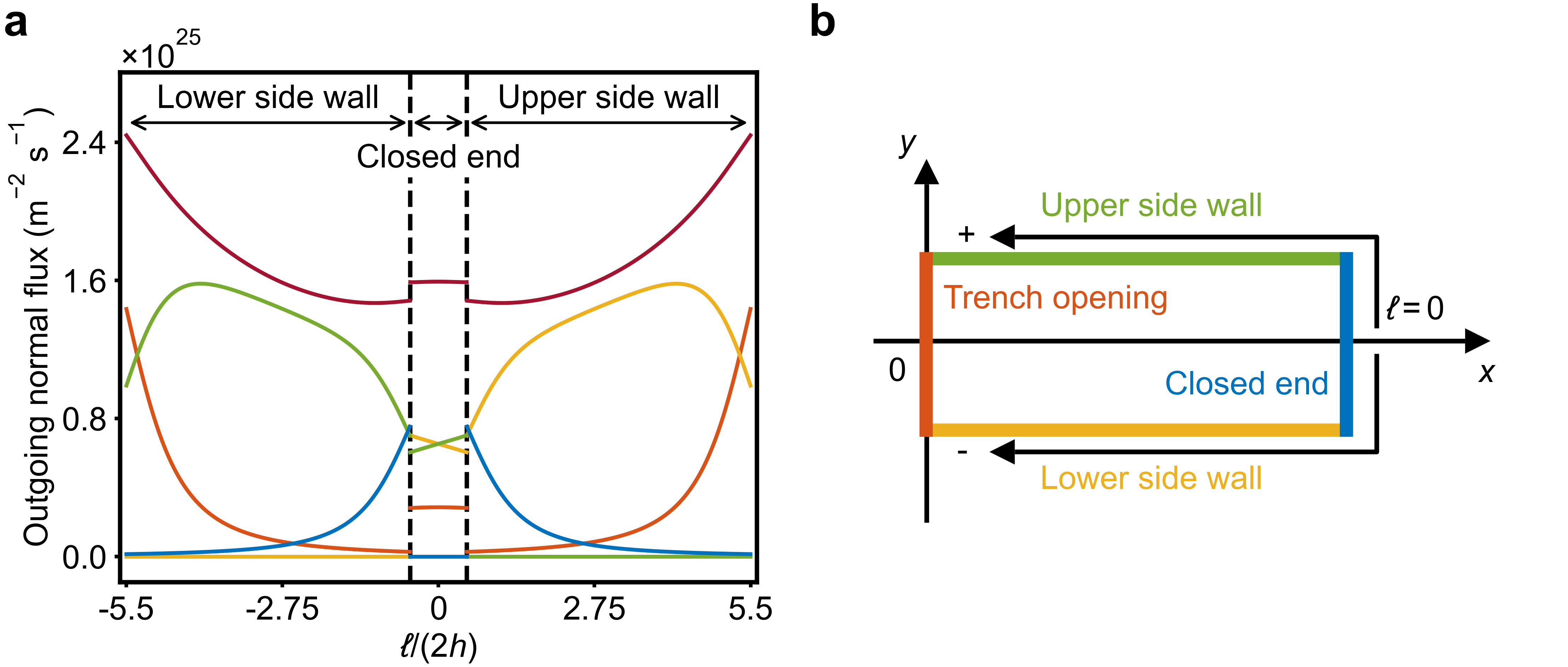}
    \caption{\textbf{Contributions of the individual boundaries to the outgoing normal flux of the reactant.}
    Same case as in Fig. 4 of the main text.
    \textbf{a} Outgoing normal flux of the reactant against $\ell$, the position along the wall measured from the center of the closed end and positive toward the upper side wall, normalized by the trench height $2h$: the resulting flux (red) and the contributions from the trench opening (orange), the upper side wall (green), the lower side wall (yellow) and the closed end (blue).
    Dashed lines, where the side walls meet the closed end.
    \textbf{b} Schematic of the trench showing $\ell$, with each boundary colored as in \textbf{a}.
    }
\end{figure}

\clearpage
\begin{figure}[!ht]
    \centering
    \includegraphics[width=0.98\linewidth]{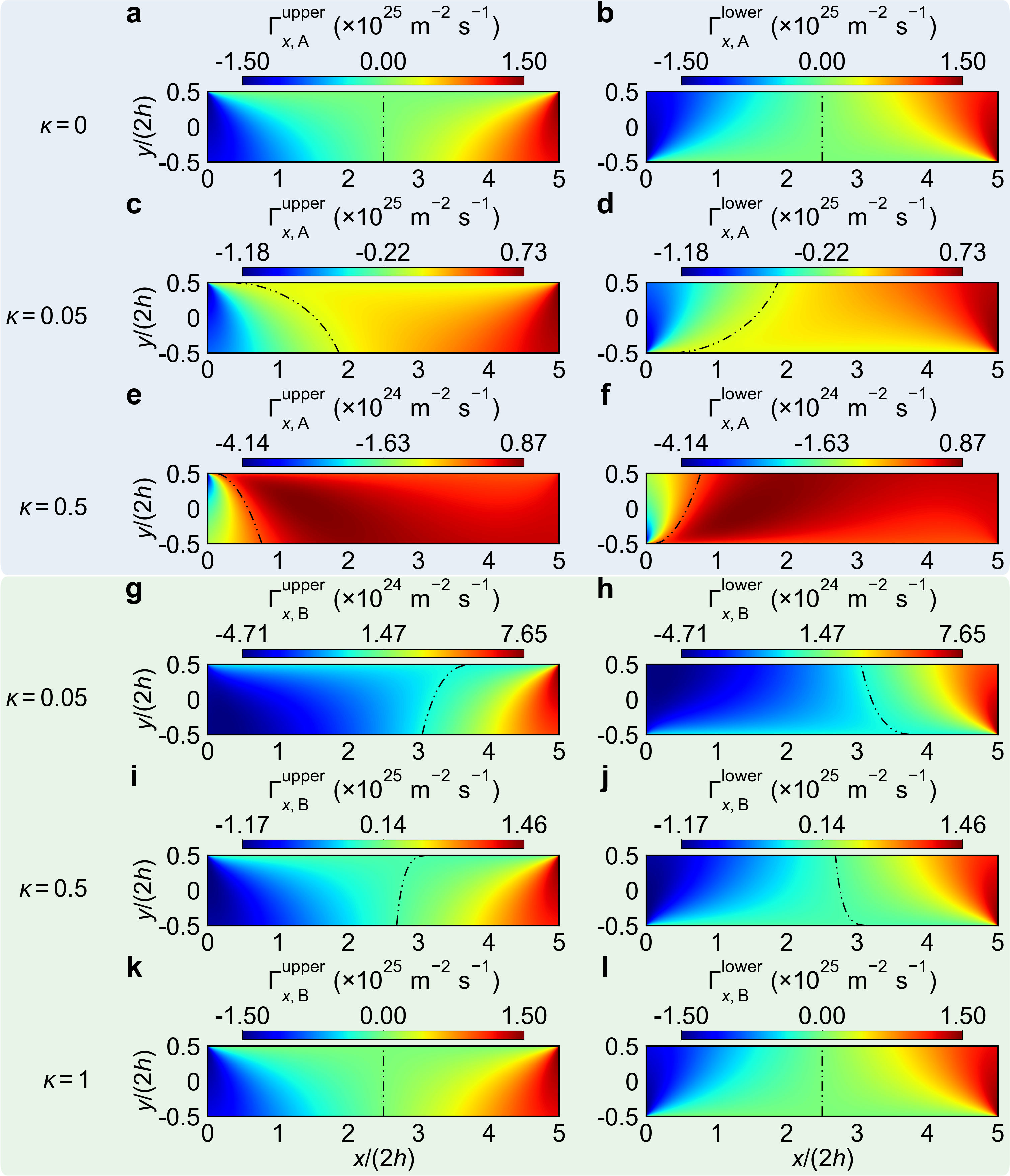}
    \caption{\textbf{Side wall contributions to the molecular fluxes along $x$ for various reaction probabilities.}
    The contributions from the integral solution are shown at an aspect ratio of $5$.
    The coordinates $x$ and $y$ are normalized by the trench height $2h$.
    Each contribution is written as $\Gamma_{x,i}^{b}$: the superscript $b$ is the upper or lower side wall; the subscript $i$ is the reactant $\mathrm{A}$ or the product $\mathrm{B}$.
    \textbf{a}, \textbf{b} $\Gamma_{x,\mathrm{A}}^{\mathrm{upper}}$ and $\Gamma_{x,\mathrm{A}}^{\mathrm{lower}}$ at $\kappa=0$; \textbf{c}, \textbf{d} at $\kappa=0.05$; \textbf{e}, \textbf{f} at $\kappa=0.5$.
    \textbf{g}, \textbf{h} $\Gamma_{x,\mathrm{B}}^{\mathrm{upper}}$ and $\Gamma_{x,\mathrm{B}}^{\mathrm{lower}}$ at $\kappa=0.05$; \textbf{i}, \textbf{j} at $\kappa=0.5$; \textbf{k}, \textbf{l} at $\kappa=1$.
    Each row is labeled with its value of $\kappa$.
    Dot-dot-dashed lines, where the side wall contributions reverse direction along $x$.
    }
\end{figure}

\clearpage
\begin{figure}[!ht]
    \centering
    \includegraphics[width=\linewidth]{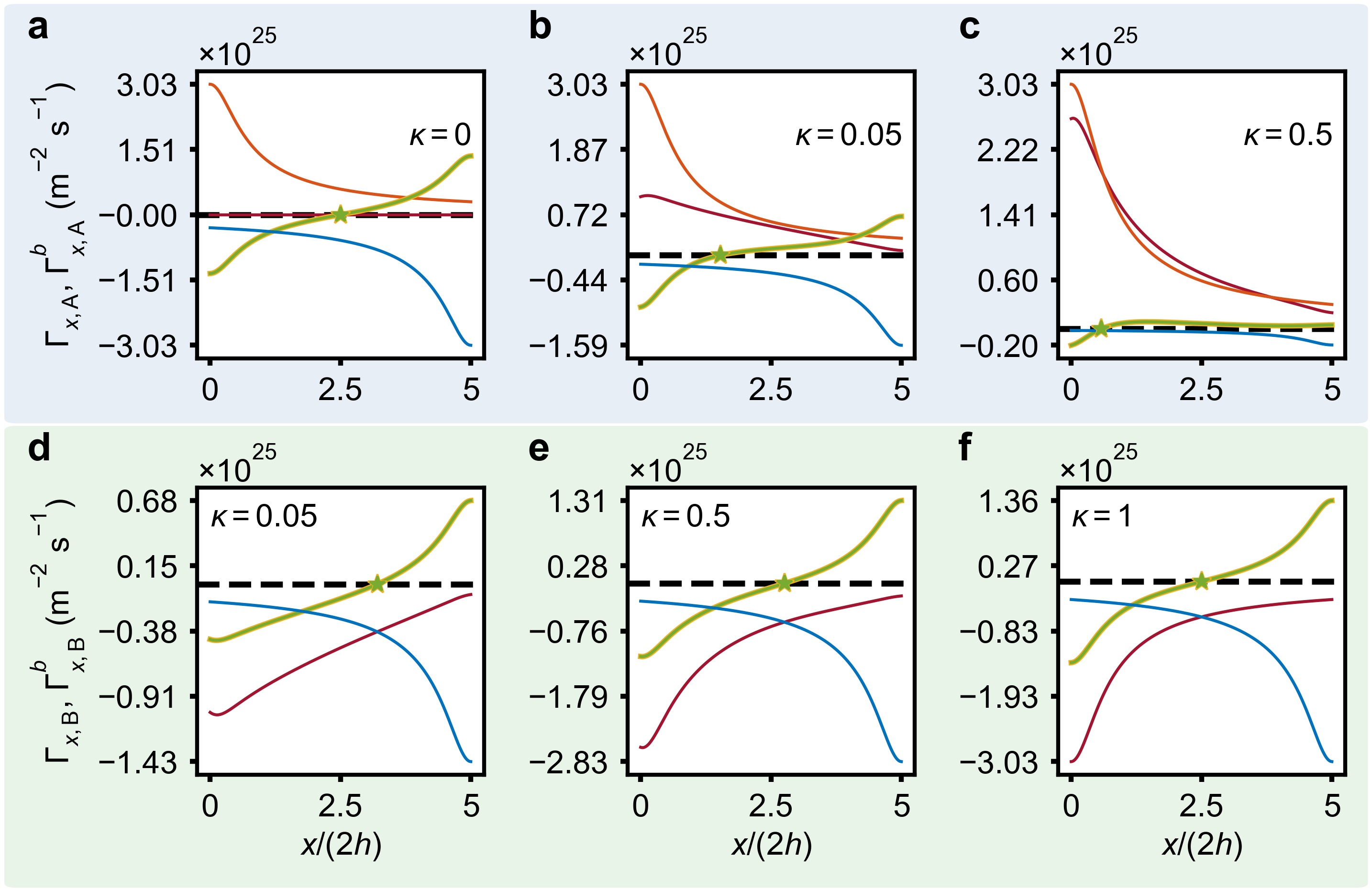}
    \caption{\textbf{Contributions of the individual boundaries to the molecular fluxes along $x$ on the centerline for various reaction probabilities.}
    The contributions from the integral solution are shown along the centerline ($y=0$) at an aspect ratio of $5$.
    The coordinate $x$ is normalized by the trench height $2h$.
    The resulting flux is written as $\Gamma_{x,i}$ and each contribution as $\Gamma_{x,i}^{b}$: the superscript $b$ is the trench opening, the upper or lower side wall or the closed end; the subscript $i$ is the reactant $\mathrm{A}$ or the product $\mathrm{B}$.
    \textbf{a--c} $\Gamma_{x,\mathrm{A}}$ and $\Gamma_{x,\mathrm{A}}^{b}$ at reaction probabilities $\kappa=0$, $0.05$ and $0.5$.
    \textbf{d--f} $\Gamma_{x,\mathrm{B}}$ and $\Gamma_{x,\mathrm{B}}^{b}$ at $\kappa=0.05$, $0.5$ and $1$.
    Red, the resulting flux; orange, the contribution from the opening; green, the upper side wall; yellow, the lower side wall; blue, the closed end.
    The opening does not contribute to the product.
    The upper and lower side wall contributions coincide along the centerline.
    Dashed lines, zero flux; stars, where the side wall contributions reverse direction along $x$.
    Each star takes the color of its curve.
    }
\end{figure}